\documentclass[letterpaper,journal]{IEEEtran}
\usepackage{amsmath,amsfonts,amssymb}
\usepackage{booktabs}
\usepackage{algorithm}
\usepackage{algorithmic}

\usepackage{array}
\usepackage[caption=false,font=normalsize,labelfont=sf,textfont=sf]{subfig}

\usepackage{textcomp}
\usepackage{stfloats}
\usepackage{verbatim}
\usepackage{graphicx}

\usepackage[T1]{fontenc}
\usepackage[utf8]{inputenc}
\usepackage[style=ieee,backend=biber]{biblatex}
\usepackage{wrapfig}
\usepackage{tabularx}
\usepackage{enumitem,kantlipsum}
\DeclareFieldFormat{doi}{}

\newtheorem{lemma}{Lemma}
\newtheorem{proposition}{Proposition}

\usepackage{cleveref}

\crefname{figure}{Fig.}{Figs.}
\Crefname{figure}{Fig.}{Figs.}

\crefname{equation}{Eq.}{Eqs.}
\Crefname{equation}{Eq.}{Eqs.}

\crefname{lemma}{Lemma}{Lemmas}
\Crefname{lemma}{Lemma}{Lemmas}

\crefname{proposition}{Proposition}{Propositions}
\Crefname{proposition}{Proposition}{Propositions}

\crefname{remark}{Remark}{Remarks}
\Crefname{remark}{Remark}{Remarks}

\crefname{section}{Section}{Sections}
\Crefname{section}{Section}{Sections}
\crefname{algorithm}{Algorithm}{Algorithms}
\Crefname{algorithm}{Algorithm}{Algorithms}
\crefname{appsec}{Appendix}{Appendices}
\Crefname{appsec}{Appendix}{Appendices}

\usepackage{bm}
\usepackage{makecell}
\usepackage{pifont}
\usepackage{url}
\usepackage{microtype}

\usepackage{balance}
\usepackage{xcolor}
\usepackage{tikz}
\usetikzlibrary{arrows.meta,positioning}

\newcolumntype{Y}{>{\centering\arraybackslash}X}
\newenvironment{revision}{\begingroup\color{black}}{\endgroup}
\newcommand{\rev}[1]{{\color{black}#1}}
\newcommand{\roundTwo}[1]{{\color{black}#1}}

\AtBeginDocument{%
  \setlength{\abovedisplayskip}{5pt plus 2pt minus 1pt}%
  \setlength{\belowdisplayskip}{5pt plus 2pt minus 1pt}%
}

\begin{document}
\captionsetup[subfigure]{font=small, labelfont=small}
\title{Uncertainty-Aware Point-Cloud Beamforming and Rank-Aware Scheduling for Dynamic Digital-Twin Maintenance in Near-Field ISAC}

\author{Zijun Wang, Junchi Liu, Jiaying Ren, Tzu-Han Chou, Shawn Tsai, Rui Zhang
\thanks{This work was supported in part by the CSD, MediaTek Inc. USA, under Grant 103764, and in part by the National Science Foundation, under Grant ECCS 2512911 and SSF-2549124.}
\thanks{Zijun Wang, Junchi Liu, and Rui Zhang are with the Department of Electrical and Computer Engineering, The State University of New York at Buffalo, Buffalo, NY, USA (e-mail: zwang267@buffalo.edu; junchili@buffalo.edu; rzhang45@buffalo.edu).}
\thanks{Jiaying Ren, Tzu-Han Chou, and Shawn Tsai are with the CSD, MediaTek Inc. USA, San Diego, CA 92122 USA (e-mail: jiaying.ren@mediatek.com; Tzu-Han.Chou@mediatek.com; shawn.tsai@mediatek.com).}
\thanks{Corresponding author: Rui Zhang.}
}

\maketitle

\begin{abstract}
\rev{Digital twins (DTs) provide channel priors for near-field integrated sensing and communication (ISAC). As the user equipment (UE) and environmental objects move, their states need to be updated to maintain useful DT channel predictions. This paper develops uncertainty-aware beamforming and sensing scheduling to obtain measurements for these updates while meeting communication requirements. UE state estimates and point-cloud-based object tracking define uncertainty regions, which are sampled in the polar domain according to steering-vector correlation to generate DT channel samples. Sensing cells are grouped under effective-rank and probing-power limits for sequential sensing. For each group, communication-first alternating optimization maximizes the minimum sensing power subject to communication and transmit-power constraints. Prediction-based decisions select beam reuse, beamforming reoptimization within existing groups and transmit subspaces, or a full update. Measurements from the sequential sensing slots update the tracked states and the DT for subsequent channel prediction and beamforming. Numerical results show higher minimum sensing gain and improved tracking accuracy, lower maximum group effective rank, and shorter beam-design time, with sustained communication performance under mobility and line-of-sight blockage.}
\end{abstract}
\begin{IEEEkeywords}
Integrated sensing and communication, near-field beamforming, digital twin, robust beamforming, extended-object tracking.
\end{IEEEkeywords}

\section{Introduction}
\begin{figure*}[t]
\centering
\includegraphics[width=0.9\textwidth]{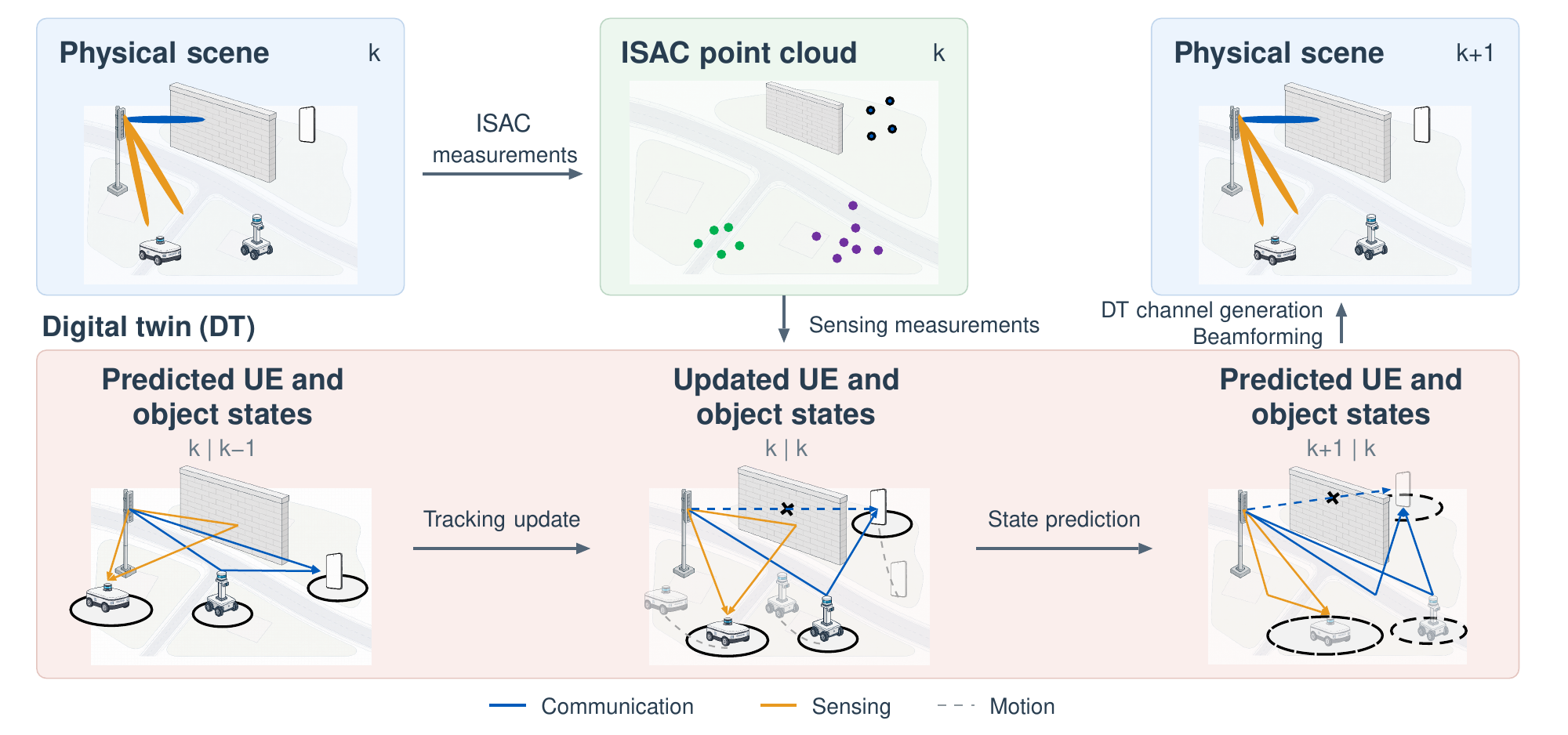}
\color{black}
\captionsetup{labelfont+={color=black},textfont+={color=black}}
\caption{Illustration of dynamic DT maintenance over successive sensing cycles. Sensing measurements update the tracked states, which are predicted for subsequent DT channel generation and beamforming. Blue and orange lines indicate communication and sensing, respectively. The ellipses indicate UE and object uncertainty regions.}
\label{fig:dt_state_update}
\end{figure*}

\begingroup\color{black}
\IEEEPARstart{I}{ntegrated} sensing and communication (ISAC) allows data transmission and environmental sensing to share spectrum, antenna arrays, and signal-processing resources \cite{Liu2022ISACSurvey}. The wide bandwidths available in high-frequency bands support high-rate communication and fine range resolution for sensing, making these bands attractive for ISAC. Large antenna arrays provide the beamforming gain needed to compensate for propagation loss in these bands and improve spatial selectivity. Meanwhile, the combination of large physical apertures and short wavelengths extends the radiating near-field region to practical communication distances \cite{Zhi2024XLSpatialNonstationarities}. In this region, spherical-wave propagation makes the array response depend jointly on angle and distance, enabling range--angle beam focusing \cite{Zhang2022BeamFocusing,Zhi2026ArrayGeometries}. These focusing benefits depend on accurate geometric information about the user equipment (UE) and the environmental objects involved in communication and sensing. In mobile environments, UE motion changes the desired focusing location, while moving objects alter reflection, blockage, and scattering conditions. Their motion can therefore invalidate the channel priors and sensing locations used by the beamformer, leading to beam misalignment, communication-rate loss, and sensing-gain loss.

Digital twins (DTs) model the propagation scene and its channels \cite{Nguyen2021DT5G}. DT-aided communication and ISAC use the scene model to generate channel priors for beamforming \cite{Jiang2023DTBeamPrediction,Jiang2024DTISAC,Gong2025DToC}. In dynamic near-field environments, maintaining useful DT priors requires updates to the UE and environmental-object states. The tracker uses ISAC measurements to update these states, while the beam design sets the sensing resources used to collect the measurements. The updated DT then generates channel priors for subsequent beamforming. Dynamic DT maintenance thus couples current communication and sensing decisions with future channel prediction: the base station (BS) must sustain communication while allocating sensing resources to track the environmental objects whose motion and spatial extent affect subsequent propagation conditions.

Dynamic DT maintenance raises three coupled design challenges. First, communication and sensing requirements must account for uncertainty in the estimated UE position and object states. Measurement noise and motion-prediction errors introduce uncertainty into the UE position and environmental-object states. UE position uncertainty affects beam alignment and the communication quality, while object motion uncertainty and spatial extent determine the regions that require sensing for subsequent tracking and DT updates \cite{Granstrom2020PMBM}. These continuous regions need to be represented by a finite set of DT channel samples for beamforming optimization. The sampling must account for how the near-field array response changes with angle and distance.%

Second, sensing coverage over these uncertainty regions is constrained by the transmit resources shared with communication.  A finite RF-chain budget limits the number of independent transmit beams available in each slot and therefore bounds the sensing-covariance rank. The spatial extent of the regions and the correlation of their near-field array responses affect how efficiently the available beams illuminate the sampled sensing locations. A low-rank design can still require substantial power when its beams weakly illuminate some locations. We partition the sampled cells within the object uncertainty regions into groups, with one group assigned to each fixed-duration sensing slot. The BS probes the groups sequentially while maintaining the communication constraints in every slot. Measurements from all groups are combined for one tracking update, completing a sensing cycle. This distributes the sensing requirements across slots, but additional groups increase the time needed to complete a sensing cycle.

Third, the BS must decide when to update its transmit beams as the tracked UE and object states change. As UEs and objects move, the predicted locations and propagation conditions change, so previously designed beams may gradually lose alignment or provide insufficient sensing coverage. Frequent redesign increases the computational workload, while prolonged reuse can degrade communication and sensing performance. The update rule must therefore use predicted changes to decide when the current beams can \rev{satisfy the communication and sensing requirements and when redesign is needed}.

This paper develops uncertainty-aware beamforming and sensing scheduling for dynamic DT maintenance in communication-centric near-field ISAC. UE state estimates and point-cloud-based extended-object tracking define uncertainty regions, which are sampled in the polar domain for DT channel generation. The resulting channel samples guide communication-first beamforming and sensing-cell grouping \rev{under sensing-rank and power limits}. Prediction-based decisions select beam reuse, beamforming reoptimization within existing groups and transmit subspaces, or reconstruction of the groups and subspaces. Sequential ISAC measurements update the tracked UE and environmental-object states. \rev{\Cref{fig:dt_state_update} illustrates these tracking updates and the state prediction used for subsequent DT channel generation and beamforming.}
\par\endgroup

The main contributions are summarized as follows.
\begingroup\color{black}
\begin{itemize}
\item We formulate a communication-centric near-field ISAC problem for dynamic DT maintenance, coupling communication requirements under UE position uncertainty with \rev{sensing power at sampled positions} in extended-object uncertainty regions to obtain measurements for subsequent DT state updates.

\item We develop \rev{polar sampling based on steering-vector correlation} to translate tracking uncertainty into DT channel samples for communication signal-to-interference-plus-noise ratio (SINR) and sensing-power constraints. A communication-first alternating optimization updates the \rev{unit-norm communication beamforming vector} and jointly optimizes communication power and sensing covariance while retaining a rank-one communication covariance.

\item We develop sensing-cell grouping under effective-rank and \rev{normalized probing-power} limits, \rev{with upper and lower bounds on the power estimate used for grouping}. Using precomputed steering-vector inner products, a greedy algorithm balances group power requirements and adaptively selects the group count for \rev{sequential sensing}. Prediction-based updates select beam reuse, reoptimization within existing groups and transmit subspaces, or their reconstruction.
\end{itemize}
\par\endgroup

{\color{black}Numerical evaluations examine sensing gain, communication performance, tracking accuracy, and beam-design time under object motion and blockage.\par}

The rest of this paper is organized as follows. {\color{black}\Cref{sec:related_work} reviews related work.} \Cref{sec:system_model} introduces the system model and DT channel generation. {\color{black}\Cref{sec:tracking_sampling_sdr} presents uncertainty-region construction, polar-domain sampling, and DT-assisted beamforming. \Cref{sec:partition_sensing_update} \rev{develops sensing-cell grouping and prediction-based beam updates}. \Cref{sec:simulation_results} reports simulation results. \rev{\Cref{sec:discussion} discusses processing time, sensing accuracy, and the static scene and material map in practical systems.} \Cref{sec:conclusion} concludes the paper.\par}

\rev{\emph{Notation:} Bold lowercase and uppercase letters denote vectors and matrices, respectively. \(\mathbb R\) and \(\mathbb C\) denote the real and complex number sets. \((\cdot)^T\) and \((\cdot)^H\) denote transpose and conjugate transpose. \(\|\cdot\|_2\) and \(\|\cdot\|_F\) denote the Euclidean and Frobenius norms; \(\operatorname{tr}(\cdot)\), \(\operatorname{rank}(\cdot)\), and \(\operatorname{diag}(\cdot)\) denote trace, rank, and diagonal-matrix construction. \(\mathbb E\{\cdot\}\), \(|\cdot|\), and \(\lfloor\cdot\rfloor\) denote expectation, absolute value or set cardinality, and the floor operation. \(\succeq\mathbf0\) and \(\succ\mathbf0\) indicate positive semidefiniteness and positive definiteness. \(\mathbf I\), \(\mathbf0\), and \(\mathbf1\) denote the identity matrix, a zero vector or matrix, and the all-one vector. \(\mathcal{CN}\) denotes a circularly symmetric complex Gaussian distribution, and \(j\) is the imaginary unit.}

\begingroup\color{black}
\section{Related Work}
\label{sec:related_work}
This section reviews DT-assisted beamforming and near-field ISAC, point-cloud propagation modeling and extended-object tracking, and prior-aware beamforming, sensing beam requirements, and beam updates. The discussion compares the problems addressed by these studies with the requirements of dynamic DT maintenance.

\subsection{Digital-Twin-Assisted Beamforming and Near-Field ISAC}

Environmental DTs provide prior information for Bayesian channel estimation \cite{DelMoro2025BayesianEMDT}, while \cite{DelMoro2025LimitedPrior} studies low-rank channel estimation when the DT provides only limited propagation-path information. The approach in \cite{Alikhani2025DTAidedCE} predicts and calibrates zone-specific channel subspaces for channel estimation, whereas \cite{Gong2025DToC} uses a diffusion model to generate statistical channel state information from UE positions. These studies focus on estimating or generating channel information, rather than allocating sensing power for subsequent object-state updates.

For ISAC beamforming, \cite{Jiang2024DTISAC} uses an environmental DT to identify a dominant sensing-path component and maximizes its sensing signal-to-noise ratio (SNR) under a communication SINR requirement. Its sensing objective concerns the selected path, rather than the sensing response over tracking-based extended-object uncertainty regions. The near-field vehicular design in \cite{Yang2026NearFieldDT} considers particle-filter vehicle tracking and jointly optimizes vehicle--roadside-unit association, semantic extraction, beamforming, and computing resources. Our formulation allocates sensing power over tracking-based object uncertainty regions and groups sensing cells under rank and probing-power limits.

\subsection{Point-Cloud Propagation Modeling and Extended-Object Tracking}

Point-cloud ray-launching methods compute propagation paths from environmental geometry, including noisy dense point clouds \cite{Vaara2024PointCloudRT,Vaara2025NoisyPointCloudRT}, while RayProNet uses a neural point-field representation to predict propagation power in three-dimensional environments \cite{Cao2024RayProNet}. Their point clouds represent scene geometry, rather than sensing detections used to estimate moving-object states. PMBM filtering estimates the motion and spatial extent of multiple objects while accounting for state uncertainty and unknown data associations \cite{Granstrom2020PMBM}, but its filtering formulation does not include ISAC beam design. Here, the state distributions obtained from measurement point clouds define the uncertainty regions for DT channel generation and the sensing-power requirements for subsequent state updates.

\subsection{Prior-Aware Beamforming, Sensing Beam Requirements, and Beam Updates}

Prior-aware ISAC beamforming uses target-location distributions to optimize posterior sensing-error bounds \cite{Xu2024PriorInfo,Yao2025OptimalBeamforming}, while extended-target designs incorporate spatial geometry and extent information \cite{Wang2024ExtendedTargets,Zhou2026ExtendedTarget}. For ISAC assisted by reconfigurable intelligent surfaces, \cite{Jin2026MovableAntennaISAC} jointly optimizes beamforming and movable antenna positions while accounting for self-interference. For a single-target, single-user formulation with a random target angle, \cite{Xu2024HowManySensingBeams} proves that at most one dedicated sensing beam is needed to minimize the periodic posterior Cram\'er--Rao bound under a communication-rate requirement. For downlink ISAC, \cite{Attiah2024BeamformerBounds} derives upper bounds on the total number of communication and sensing beams needed. The analysis uses the Bayesian Cram\'er--Rao bound as the sensing metric under communication SINR and total transmit-power constraints. These bounds do not provide a grouping rule for sensing cells under per-position sensing-power requirements and a per-slot sensing-rank limit. The grouping considered here controls both the effective rank and normalized probing power of the selected transmit subspaces.

Event-based beam tracking schedules channel acquisition to balance communication reliability and update overhead \cite{Karacora2023EventBeamTracking}. Sensing-assisted beam tracking predicts motion from position and velocity information and adapts beamwidth using a precomputed codebook \cite{Chen2026SensingBeamTracking}, while learning-based predictive beamforming maps radar echoes or vehicle behavior to future beamformers \cite{Wang2024PredictiveV2I,Zhang2024ComplexVehicleBF}. These designs address channel acquisition, beamwidth adaptation, or beamformer prediction. Our update rule also determines when existing sensing-cell groups and transmit subspaces can be retained and when they need reconstruction.

\par\endgroup

\section{System Model}
\label{sec:system_model}
We consider a communication-centric near-field ISAC system.
\rev{A base station (BS) operates at carrier wavelength $\lambda_c$ and uses an $N_t$-element uniform linear array (ULA) with half-wavelength inter-antenna spacing $d_{\rm ant}=\lambda_c/2$. It serves one downlink UE and senses surrounding objects indexed by $\mathcal{I}\triangleq\{1,\ldots,I\}$.} The same array is used for transmission and monostatic sensing reception.

\subsection{Near-Field ISAC Signal Model}
\label{subsec:commcentric_isac}

\roundTwo{We represent a real passband signal at frequency $f$ as $\operatorname{Re}\{u(t)e^{-\mathrm j2\pi ft}\}$, where $u(t)$ is its complex envelope. A delay $\tau_d$ contributes the factor $e^{\mathrm j2\pi f\tau_d}$. We use this convention for all transmit and receive signals and DT channels. When converting from the $e^{\mathrm j2\pi ft}$ convention, we conjugate both the complex envelopes and the channel coefficients. For a reciprocal path, let $\mathbf g_f$ be the normalized receive steering vector and define the transmit steering vector as $\mathbf a_f=\mathbf g_f^*$, where $(\cdot)^*$ denotes elementwise conjugation. The transmit response to a beam $\mathbf w$ is $\mathbf g_f^T\mathbf w=\mathbf a_f^H\mathbf w$.}

The BS transmits one communication codeword and \(N_s\) dedicated sensing waveforms, i.e., \(1+N_s\) orthogonal waveforms. The transmit signal is
\begin{equation}
    \mathbf{x}(t)
    =
    \mathbf{w}_{c}s_{c}(t)
    +
    \sum_{m=1}^{N_s}
    \mathbf{w}_{s,m}s_{s,m}(t),
    \label{eq:tx_signal}
\end{equation}
where \(\mathbf{w}_c\) is the communication beam and \(\mathbf{w}_{s,m}\) is the \(m\)-th sensing beam. Following multi-waveform MIMO radar and ISAC models \cite{Hua2012OrthogonalMIMORadar,Liu2022CRB}, the \rev{waveforms} are mutually orthogonal and unit-power over \rev{one sensing slot}. Hence,
\begin{equation}
    \mathbf{Q}
    =
    \mathbb{E}\{\mathbf{x}(t)\mathbf{x}^H(t)\}
    =
    \mathbf{W}_c+\mathbf{W}_s,
    \label{eq:total_covariance}
\end{equation}
where
\begin{equation}
    \mathbf{W}_c=\mathbf{w}_c\mathbf{w}_c^H,
    \;
    \mathbf{W}_s=\sum_{m=1}^{N_s}\mathbf{w}_{s,m}\mathbf{w}_{s,m}^H.
    \label{eq:comm_sensing_covariances}
\end{equation}
Thus, \(\operatorname{rank}(\mathbf{W}_c)=1\) and \(\operatorname{rank}(\mathbf{W}_s)\leq N_s\). Equality holds when the implemented sensing beams are linearly independent.

For large arrays, a fully digital implementation can be costly in power consumption and hardware complexity.
\rev{Practical systems therefore often use hybrid analog-digital beamforming. The available RF chains limit the number of independent transmit streams per slot. Standard methods for constructing hybrid precoders can approximate finite-dimensional digital beam designs \cite{Ayach2014SparseHybrid,Sohrabi2016HybridBF,Li2025HybridISACWaveform}.}
We formulate the beamforming design using the fully digital communication and sensing covariances \((\mathbf W_c,\mathbf W_s)\). The \rev{sensing-cell grouping} in \Cref{sec:partition_sensing_update} \rev{controls the sensing-covariance rank}.
If a hybrid transmitter with \(N_{\rm RF}\) RF chains is used, the stream count should satisfy
\(1+N_s\leq N_{\rm RF}\).
Thus, \rev{the per-slot sensing-rank limit} used later bounds the number of independent sensing \rev{waveforms generated in each slot}.

 Let $\mathbf{h}_u\in\mathbb{C}^{N_t}$ denote a DT-generated \rev{communication-channel sample} \rev{for the UE}.
The received signal is
\begin{equation}
    y_u(t)
    =
    \mathbf{h}_u^H\mathbf{w}_cs_c(t)
    +
    \sum_{m=1}^{N_s}\mathbf{h}_u^H\mathbf{w}_{s,m}s_{s,m}(t)
    +
    n_u(t),
    \label{eq:rx_user_signal}
\end{equation}
where $n_u(t)\sim\mathcal{CN}(0,\sigma_u^2)$.
The sensing waveforms are not decoded \rev{at the UE} and are therefore treated as interference.
The resulting downlink SINR is
\begin{equation}
    \Gamma_u
    =
    \frac{\mathbf{h}_u^H\mathbf{W}_c\mathbf{h}_u}
    {\mathbf{h}_u^H\mathbf{W}_s\mathbf{h}_u+\sigma_u^2}.
    \label{eq:sinr_single_user}
\end{equation}

For sensing, let $\mathbf{H}_i\in\mathbb{C}^{N_t\times N_t}$ denote the DT-generated \rev{monostatic sensing-channel matrix} for object $i$. Range-Doppler processing is discussed later. Here, we omit the corresponding indices and focus on the \rev{transmit covariance used for beamforming}.

The received sensing echo is
\begin{equation}
    \mathbf{y}_{i}^{\rm s}(t)
    =
    \mathbf{H}_{i}\mathbf{x}(t)
    +
    \mathbf{n}_{i}^{\rm s}(t).
    \label{eq:sensing_rx_signal}
\end{equation}
Using the waveform orthogonality, the \rev{sensing power (received sensing-signal power)} used for DT maintenance is
\begin{equation}
    \mathbb{E}\{\|\mathbf{H}_{i}\mathbf{x}(t)\|_2^2\}
    =
    \operatorname{tr}(\mathbf{H}_{i}^{H}\mathbf{H}_{i}\mathbf{Q}).
    \label{eq:sensing_gain}
\end{equation}
Thus, $\mathbf{W}_s$ interferes with downlink communication in \Cref{eq:sinr_single_user}, while both $\mathbf{W}_c$ and $\mathbf{W}_s$ contribute to sensing power through $\mathbf{Q}$ in \Cref{eq:sensing_gain}.

\subsection{Digital Twin Channel Generation}
\label{subsec:dt_channel_generation}

\rev{In the radio DT,} $\mathcal{D}_0$ contains the static scene, material map, BS configuration, and radio propagation parameters, while $\mathcal{X}$ contains the time-varying environmental-object state. \rev{When generating channels with the DT}, the position of the UE or object of interest is an input to the channel generator, and $\mathcal{X}$ represents the other dynamic objects that may affect propagation.

In this work, the DT channel generator is implemented using Sionna RT, an open-source differentiable ray-tracing engine for radio propagation modeling \cite{Hoydis2023SionnaRT,AitAoudia2025SionnaRTTechReport}.
For a candidate UE position $\mathbf{p}_u\in\mathbb{R}^d$ under the current dynamic DT state, the DT \rev{generates the communication-channel sample as}
\(\mathbf h_u=\Phi_{\rm c}(\mathbf p_u;\mathcal D_0,\mathcal X)\in\mathbb C^{N_t}\).
Similarly, for object $i$ at a candidate position $\mathbf{p}_i$, the DT generates the \rev{monostatic sensing-channel matrix} as
\(\mathbf H_i=\Phi_{\rm s,i}(\mathbf p_i;\mathcal D_0,\mathcal X)\in\mathbb C^{N_t\times N_t}\).
 The mapping $\Phi_{\rm s,i}$ is object-specific and depends on the current dynamic environment.
 It captures object-level geometry, extent, material, blockage, reflection, and scattering effects.

\section{Tracking-Driven Uncertainty Regions and DT-Sampled Beamforming}
\label{sec:tracking_sampling_sdr}

This section constructs tracking-based uncertainty regions and converts them into DT-sampled beamforming constraints.
\rev{The analytical near-field model determines the polar sampling grid through column coherence; the DT generates the channel coefficients used by the optimizer.}

\subsection{\rev{PMBM-GGIW Tracking and Uncertainty Regions}}
\label{subsec:pmbm_ggiw_regions}

In a scene with extended objects, \rev{sensing measurements extracted from the received echoes} must be associated with existing objects, newly born objects, or clutter.
\rev{A Poisson multi-Bernoulli mixture (PMBM) filter represents} not-yet-detected objects with a Poisson point process (PPP) component and detected objects with a multi-Bernoulli mixture. It therefore handles measurement partitioning, data association, birth, survival, and death.

For a confirmed detected object $i$, the Bernoulli component gives the existence probability $r_i$. Conditioned on existence, \rev{the Gamma--Gaussian--inverse-Wishart (GGIW) density is} \cite{Granstrom2020PMBM}
\begin{equation}
    p(\gamma_i,\boldsymbol{\xi}_i,\mathbf{X}_i)
    =
    \mathcal{G}(\gamma_i;\alpha_i,\beta_i)
    \mathcal{N}(\boldsymbol{\xi}_i;\mathbf{m}_i,\mathbf{P}_i)
    \mathcal{IW}(\mathbf{X}_i;\nu_i,\mathbf{V}_i),
    \label{eq:ggiw_density_main}
\end{equation}
where \(\gamma_i\) is the measurement rate, \(\alpha_i\) and \(\beta_i\) are its Gamma parameters,
\(\boldsymbol{\xi}_i\) is the object-center motion state with mean \(\mathbf m_i\) and covariance \(\mathbf P_i\),
and \(\mathbf X_i\) is the two-dimensional extent matrix with inverse-Wishart parameters \(\nu_i\) and \(\mathbf V_i\).
Let \(\mathbf{H}_p\) extract the object-center position from the motion state.
We use
\(\widehat{\mathbf{c}}_i=\mathbf{H}_p\mathbf{m}_i\),
\(\mathbf{P}_{c,i}=\mathbf{H}_p\mathbf{P}_i\mathbf{H}_p^T\),
and
\(\widehat{\mathbf{X}}_i=\mathbf{V}_i/(\nu_i-6)\)
as the predicted object center, center covariance, and mean-extent estimate.
The existence probability and measurement-rate estimate are retained by the tracker, while the beamforming design below
uses the resulting uncertainty regions directly.
For environmental object $i$, we define the \rev{object uncertainty region}
\begin{equation}
    \mathcal{R}_i
    =
    \left\{
    \mathbf{p}\in\mathbb{R}^{2}:
    (\mathbf{p}-\widehat{\mathbf{c}}_i)^T
    \boldsymbol{\Sigma}_i^{-1}
    (\mathbf{p}-\widehat{\mathbf{c}}_i)
    \leq
    \rho_i^2
    \right\},
    \label{eq:object_uncertainty_region}
\end{equation}
\rev{where $\boldsymbol{\Sigma}_i=\mathbf{P}_{c,i}+c_X\widehat{\mathbf{X}}_i$. The coefficient $c_X\geq0$ controls the contribution of physical extent to the object uncertainty region, and $\rho_i$ determines the confidence radius.} \rev{For the UE}, we similarly define
\begin{equation}
    \mathcal{R}_u
    =
    \left\{
    \mathbf{p}\in\mathbb{R}^{2}:
    (\mathbf{p}-\widehat{\mathbf{c}}_u)^T
    \boldsymbol{\Sigma}_{u}^{-1}
    (\mathbf{p}-\widehat{\mathbf{c}}_u)
    \leq
    \rho_u^2
    \right\},
    \label{eq:user_uncertainty_region}
\end{equation}
 where $\widehat{\mathbf{c}}_u$ is the predicted UE center,
$\boldsymbol{\Sigma}_u=\mathbf{H}_p\mathbf{P}_u\mathbf{H}_p^T$ is the UE position covariance, and $\rho_u$ is the UE confidence radius.
The region $\mathcal{R}_u$ represents the set of plausible UE positions over which the DT generates communication-channel samples for robust beamforming.

\subsection{Semi-Infinite DT-Assisted Semidefinite Relaxation and Polar-Domain Constraint Sampling}
\label{subsec:semi_infinite_and_polar_sdr}

 We next convert the \rev{uncertainty regions obtained from tracking} into DT-sampled beamforming constraints. 
For any $\mathbf{p}\in\mathcal{R}_u$, the DT generates a \rev{communication-channel sample} $\mathbf{h}_u(\mathbf{p})=\Phi_{\rm c}(\mathbf{p};\mathcal{D}_0,\mathcal{X})$. For any $\mathbf{p}\in\mathcal{R}_i$, it generates the \rev{monostatic sensing-channel matrix} $\mathbf{H}_i(\mathbf{p})=\Phi_{\rm s,i}(\mathbf{p};\mathcal{D}_0,\mathcal{X})$, and the sensing power is $g_i(\mathbf{p};\mathbf{W}_c,\mathbf{W}_s)=\operatorname{tr}\{\mathbf{H}_i^H(\mathbf{p})\mathbf{H}_i(\mathbf{p})(\mathbf{W}_c+\mathbf{W}_s)\}$.

A DT-assisted extension of the single-target design in \cite{Jiang2024DTISAC} is the following \rev{semi-infinite semidefinite relaxation (SDR)}. The variables are $(\mathbf{W}_c,\mathbf{W}_s,\tau)$.
{\color{black}
Here $\Gamma_{\min}>0$ is the required downlink SINR threshold and
$P_{\max}>0$ is the BS transmit-power limit.
}
{\small\color{black}
\begin{subequations}
\label{prob:P0_semicontinuous}
\begin{align}
    \mathcal{P}_0:\;
    \max \;
    & \tau
    \label{prob:P0_obj}\\
    \mathrm{s.t.}\;
    & \mathbf{h}_u^H(\mathbf{p})(\mathbf{W}_c-\Gamma_{\min}\mathbf{W}_s)\mathbf{h}_u(\mathbf{p})
      \geq \Gamma_{\min}\sigma_u^2,
      \; \forall \mathbf{p}\in\mathcal{R}_u,
    \label{prob:P0_comm}\\
    & g_i(\mathbf{p};\mathbf{W}_c,\mathbf{W}_s)\geq \tau,
      \; \forall \mathbf{p}\in\mathcal{R}_i,\; i=1,\ldots,I,
    \label{prob:P0_sensing_lower}\\
    & \operatorname{tr}(\mathbf{W}_c+\mathbf{W}_s)\leq P_{\max},
    \label{prob:P0_power}\\
    & \mathbf{W}_c\succeq0,\; \mathbf{W}_s\succeq0,\; \tau\geq0.
    \label{prob:P0_psd}
\end{align}
\end{subequations}}
\rev{Here $\tau$ is the minimum sensing power over the object uncertainty regions. The problem is semi-infinite because the communication and sensing constraints must hold over continuous uncertainty regions.}

To obtain a finite set of constraints, we sample the uncertainty regions using column coherence in the polar domain.
{\color{black}In the near field, the inner-product magnitude between near-field steering vectors depends on both \rev{angle and distance}, rather than on angle alone as in the far field.} Following the polar-domain representation in \cite{Cui2022XLNearField}, for $\mathbf{p}=[x,y]^T$ we use $r(\mathbf{p})=\sqrt{x^2+y^2}$, $\theta(\mathbf{p})=x/r(\mathbf{p})$, and $\nu(\mathbf{p})=(1-\theta^2(\mathbf{p}))/r(\mathbf{p})$. The variable $\nu$ follows from the Fresnel near-field phase. See \Cref{app:polar_sampling}.

\rev{The polar-grid sampling intervals are}
\begin{equation}
    \Delta_\theta=\frac{2}{N_t},\;
    \Delta_\nu=\frac{1}{Z_\Delta},\;
    Z_\Delta=\frac{N_t^2d_{\rm ant}^2}{2\beta_\Delta^2\lambda_c},
    \label{eq:polar_grid_spacing}
\end{equation}
{\color{black}where $\beta_\Delta>0$ is fixed over the considered sensing slots
and controls the \rev{spacing between distance rings},}
and each position is mapped to the cell $b(\mathbf{p})=(k(\mathbf{p}),s(\mathbf{p}))$ with $k(\mathbf{p})=\lfloor(\theta(\mathbf{p})+1)/\Delta_\theta\rfloor$ and $s(\mathbf{p})=\lfloor\nu(\mathbf{p})/\Delta_\nu\rfloor$.

The object and UE uncertainty \rev{regions determine the polar-cell sets}
\begin{align}
    \mathcal{C}_i
    &=
    \{b(\mathbf{p}):\mathbf{p}\in\mathcal{R}_i\},
    \; i=1,\ldots,I,
    \label{eq:target_polar_cell_set}\\
    \mathcal{C}_{u}
    &=
    \{b(\mathbf{p}):\mathbf{p}\in\mathcal{R}_u\}.
    \label{eq:user_polar_cell_set}
\end{align}
\rev{The number of sampled constraints is determined by the occupied polar-cell sets.}

{\color{black}For cell $b$, let
$\mathcal V_b\triangleq\{\mathbf p:b(\mathbf p)=b\}$ denote its
physical region.}
{\color{black}For $b\in\mathcal C_i$ and
$b\in\mathcal C_u$, select representative positions
$\bar{\mathbf p}_{i,b}\in\mathcal R_i\cap\mathcal V_b$ and
$\bar{\mathbf p}_{u,b}\in\mathcal R_u\cap\mathcal V_b$,
respectively.} The DT then generates
\begin{equation}
    \mathbf{H}_{i,b}=\Phi_{\rm s,i}(\bar{\mathbf{p}}_{i,b};\mathcal{D}_0,\mathcal{X}),
    \;
    \mathbf{h}_{u,b}=\Phi_{\rm c}(\bar{\mathbf{p}}_{u,b};\mathcal{D}_0,\mathcal{X}),
    \label{eq:polar_cell_dt_channels}
\end{equation}
\rev{and we define the sensing-response matrix $\mathbf{R}_{i,b}=\mathbf{H}_{i,b}^H\mathbf{H}_{i,b}$.}

Using the DT-generated channel \rev{samples at these representative positions} to form a finite set of communication and sensing constraints for $\mathcal{P}_0$ gives the following sampled SDR:
{\small\color{black}
\begin{subequations}
\label{prob:P1_sampled_sdr}
\begin{align}
    \mathcal{P}_1:\;
    \max \;
    & \tau
    \label{prob:P1_obj}\\
    \mathrm{s.t.}\;
    & \mathbf{h}_{u,b}^H(\mathbf{W}_c-\Gamma_{\min}\mathbf{W}_s)\mathbf{h}_{u,b}
      \geq \Gamma_{\min}\sigma_u^2,
      \; b\in\mathcal{C}_u,
    \label{prob:P1_comm}\\
    & \operatorname{tr}\{\mathbf{R}_{i,b}(\mathbf{W}_c+\mathbf{W}_s)\}
      \geq \tau,
      \; i=1,\ldots,I,\; b\in\mathcal{C}_i,
    \label{prob:P1_sensing_lower}\\
    & \operatorname{tr}(\mathbf{W}_c+\mathbf{W}_s)\leq P_{\max},
    \label{prob:P1_power}\\
    & \mathbf{W}_c\succeq0,\; \mathbf{W}_s\succeq0,\; \tau\geq0.
    \label{prob:P1_psd}
\end{align}
\end{subequations}}

\begin{lemma}
\label{lem:ws_zero}
If $(\mathbf{W}_c,\mathbf{W}_s,\tau)$ is feasible for $\mathcal{P}_1$, then $(\mathbf{W}_c+\mathbf{W}_s,\mathbf{0},\tau)$ is also feasible. Consequently, $\mathcal{P}_1$ admits an optimal solution with $\mathbf{W}_s^\star=\mathbf{0}$.
\end{lemma}

\begin{IEEEproof}
Let $\widetilde{\mathbf{W}}_c=\mathbf{W}_c+\mathbf{W}_s$ and $\widetilde{\mathbf{W}}_s=\mathbf{0}$. The power and sensing constraints are unchanged because they depend on the \rev{total transmit covariance}. For each $b\in\mathcal{C}_u$,
\begin{align}
&\mathbf{h}_{u,b}^H(\widetilde{\mathbf{W}}_c-\Gamma_{\min}\widetilde{\mathbf{W}}_s)\mathbf{h}_{u,b} \nonumber\\
&=\mathbf{h}_{u,b}^H(\mathbf{W}_c-\Gamma_{\min}\mathbf{W}_s)\mathbf{h}_{u,b}
 +(1+\Gamma_{\min})\mathbf{h}_{u,b}^H\mathbf{W}_s\mathbf{h}_{u,b} \nonumber\\
&\geq \mathbf{h}_{u,b}^H(\mathbf{W}_c-\Gamma_{\min}\mathbf{W}_s)\mathbf{h}_{u,b}.
\end{align}
Thus the communication constraints remain feasible and the objective is unchanged.
\end{IEEEproof}

\rev{As shown in \Cref{lem:ws_zero}, the relaxation can transfer the dedicated sensing covariance to the communication covariance without violating the SINR constraints, because the sensing and total-power constraints depend only on the total transmit covariance $\mathbf{W}_c+\mathbf{W}_s$.}
The resulting $\mathbf{W}_c+\mathbf{W}_s$, however, is generally high-rank and does not correspond to the intended single-stream communication beam. \rev{To preserve single-stream communication, we use a rank-one communication covariance and jointly optimize a dedicated sensing covariance for coverage of the sampled object uncertainty regions.}

\subsection{Communication-First Transmit Beamforming}
\label{subsec:comm_first_rank_separated}

\rev{We develop a communication-first transmit-beamforming design for given communication and sensing channel samples.}
The design keeps the communication covariance rank one and \rev{uses the sensing covariance to design dedicated sensing beams}.
At each \rev{alternating optimization (AO)} iteration, \rev{\(\mathcal{P}_{2\rm A}\) updates the communication beamforming vector under the current sensing interference. \(\mathcal{P}_{2\rm B}\) then jointly optimizes the communication power and sensing covariance for this fixed vector.}
The same transmit-beamforming procedure is later applied group by group after
{\color{black}\rev{sensing-cell grouping}} in \Cref{sec:partition_sensing_update}.

\begin{revision}
\rev{For the given sensing-channel samples, define the sensing-cell set as the set of object--cell
pairs with nonzero channel energy:}
\begin{equation}
    \mathcal B
    \triangleq
    \bigcup_{i\in\mathcal I}
    \{(i,b):b\in\mathcal C_i,
      \operatorname{tr}(\mathbf R_{i,b})>0\},
    \;
    J=|\mathcal B|.
    \label{eq:all_sensing_cells}
\end{equation}
\rev{Each object--cell pair \((i,b)\) is called a sensing cell, where \(i\) denotes the object index and \(b\) denotes the polar-cell index.
We consider $J\geq1$ and $N_{\rm RF}\geq2$,} and let $Q_{\max}\geq1$
bound the group count. A prescribed $Q$ satisfies
$1\leq Q\leq\min\{Q_{\max},J\}$, with $Q$ nonempty sensing-cell groups.

Let $r_{\max}$ denote the prescribed sensing-rank limit. \rev{It bounds the sensing-covariance rank and the dimension of the reduced sensing covariance.}
With one communication stream, the hardware constraint is
\(r_{\max}\leq N_{\rm RF}-1\).
For communication-channel sample $b\in\mathcal C_u$, let
$\Gamma_{u,b}$ denote the SINR in \Cref{eq:sinr_single_user}
evaluated using $\mathbf h_{u,b}$.
The robust communication rate over the sample set is
\begin{equation}
    R_u
    =
    \min_{b\in\mathcal C_u}
    \log_2\!\left(1+\Gamma_{u,b}\right).
    \label{eq:robust_communication_rate}
\end{equation}
For a required rate $R_{\min}$, the constraint $R_u\geq R_{\min}$
is equivalent to $\Gamma_{u,b}\geq\Gamma_{\min}$ for every
$b\in\mathcal C_u$, where $\Gamma_{\min}=2^{R_{\min}}-1$.
In our \rev{sequential sensing} setting, each \rev{sensing-cell group occupies} one
fixed-duration slot and is subject to the same communication
constraints; its sensing constraints apply only to the object--cell
pairs assigned to that group.

The grouping procedure in \Cref{sec:partition_sensing_update}
constructs
\begin{equation}
\begin{aligned}
    \mathcal B&=\bigcup_{q=1}^{Q}G_q,
    &G_q\cap G_{q'}&=\emptyset\;(q\neq q'),\\
    1&\leq r_q\leq r_{\max},
    &\mathbf U_q^H\mathbf U_q&=\mathbf I_{r_q}.
\end{aligned}
    \label{eq:group_basis_interface}
\end{equation}
where $r_q$ is the group effective rank for group
$G_q$ and $\mathbf U_q\in\mathbb C^{N_t\times r_q}$ contains the
corresponding orthonormal eigenvectors.
\end{revision}

{\color{black}
For a fixed sensing-cell group \(G_q\) and its \rev{selected transmit basis} \(\mathbf U_q\), we temporarily suppress the group
index on \(\mathbf W_c\) and \(\mathbf W_s\) in this subsection and write
\begin{equation}
    \mathbf W_s^{(\ell-1)}
    =
    \mathbf U_q\mathbf X_q^{(\ell-1)}\mathbf U_q^H,
    \;
    \mathbf X_q^{(\ell-1)}\succeq\mathbf 0.
    \label{eq:P2_group_sensing_interface}
\end{equation}
The initialization \(\mathbf W_s^{(0)}=\mathbf 0\) is equivalent to
\(\mathbf X_q^{(0)}=\mathbf 0\).
}

\rev{At AO iteration \(\ell\)},
given \(\mathbf W_s^{(\ell-1)}\), the communication covariance is updated by
{\small
\begin{subequations}
\label{prob:P2A_comm_init}
\begin{align}
    \mathcal{P}_{2\rm A}:\;
    \min_{\mathbf W_c\succeq0}
    \;
    & \operatorname{tr}(\mathbf W_c)
    \label{prob:P2A_obj}\\
    \mathrm{s.t.}\;
    & \mathbf h_{u,b}^H
      \left(
      \mathbf W_c
      -
      \Gamma_{\min}\mathbf W_s^{(\ell-1)}
      \right)
      \mathbf h_{u,b}
      \geq
      \Gamma_{\min}\sigma_u^2,
      \; b\in\mathcal C_u,
    \label{prob:P2A_comm}\\
    & \operatorname{tr}
      \left(
      \mathbf W_c+\mathbf W_s^{(\ell-1)}
      \right)
      \leq P_{\max}.
    \label{prob:P2A_power}
\end{align}
\end{subequations}}
 Problem \(\mathcal P_{2\rm A}\) is the SDR of a multicast-type robust communication beamforming problem under the sensing interference generated by the previous iterate.
If the solution is rank one, the communication beam is recovered exactly. Otherwise, we obtain a rank-one candidate \(\widehat{\mathbf W}_c^{(\ell)}
=\widehat{\mathbf w}_c^{(\ell)}(\widehat{\mathbf w}_c^{(\ell)})^H\) by dominant-eigenvector recovery. We then rescale its power and verify its feasibility for \(\mathcal P_{2\rm A}\).

{\color{black}
\rev{We normalize the recovered communication beam to obtain the unit-norm communication beamforming vector}
\(\mathbf v_c^{(\ell)}
=\widehat{\mathbf w}_c^{(\ell)}/
\|\widehat{\mathbf w}_c^{(\ell)}\|_2\).
\(\mathcal{P}_{2\rm B}\) subsequently optimizes its communication power jointly with the
sensing covariance.
}

{\color{black}
For the \rev{fixed communication beamforming vector} \(\mathbf v_c^{(\ell)}\),
\(\mathcal{P}_{2\rm B}\) jointly optimizes the communication power and the sensing
covariance, with the latter restricted to the selected transmit
subspace:
{\footnotesize
\begin{subequations}
\label{prob:P2B_sensing_design}
\begin{align}
    \mathcal{P}_{2\rm B}:\;
    &\max_{\substack{p_{c,q}\ge0,\mathbf X_q\succeq0,\\\tau_q\ge0}}
    \;
     \tau_q
    \label{prob:P2B_obj}\\
    \mathrm{s.t.}\;
    &p_{c,q}\left|\mathbf h_{u,b}^H
      \mathbf v_c^{(\ell)}\right|^2
      -\Gamma_{\min}\mathbf h_{u,b}^H
      \mathbf U_q\mathbf X_q\mathbf U_q^H\mathbf h_{u,b}
      \geq\Gamma_{\min}\sigma_u^2,
      \; b\in\mathcal C_u,
    \label{prob:P2B_comm_margin}\\
    &p_{c,q}(\mathbf v_c^{(\ell)})^H
      \mathbf R_{i,b}\mathbf v_c^{(\ell)}
      +\operatorname{tr}\!\left(
      \mathbf U_q^H\mathbf R_{i,b}\mathbf U_q\mathbf X_q
      \right)
      \geq \tau_q,
      \; (i,b)\in G_q,
    \label{prob:P2B_sensing_lower}\\
    &p_{c,q}+\operatorname{tr}(\mathbf X_q)
      \leq P_{\max}.
    \label{prob:P2B_power}
\end{align}
\end{subequations}}
Problem \(\mathcal P_{2\rm B}\) is a convex semidefinite program (SDP) whose \rev{reduced sensing covariance} \(\mathbf X_q\) has dimension \(r_q\times r_q\). It jointly
allocates the total \rev{power available in each sensing slot} between the rank-one communication
covariance
\(p_{c,q}\mathbf v_c^{(\ell)}(\mathbf v_c^{(\ell)})^H\)
\rev{and the sensing covariance}. The optimizer returns
\(p_{c,q}^{(\ell)}\) and \(\mathbf X_q^{(\ell)}\), and
\(\mathbf W_s^{(\ell)}=\mathbf U_q\mathbf X_q^{(\ell)}\mathbf U_q^H\)
is used in the next communication update.
}

The AO loop is run for \(L_{\rm AO}\ge2\) iterations or until the sensing objective changes by less than a prescribed tolerance.
{\color{black}
A candidate replaces the current best feasible iterate only if it improves
the sensing objective while preserving feasibility. Let
\(\ell_{q,{\rm best}}\leq L_{\rm AO}\) denote the best
feasible iteration for group \(q\). Upon termination, we set
\begin{equation}
\begin{aligned}
    \widehat{\mathbf W}_{c,q}
    &=p_{c,q}^{(\ell_{q,{\rm best}})}
      \mathbf v_c^{(\ell_{q,{\rm best}})}
      (\mathbf v_c^{(\ell_{q,{\rm best}})})^H,
    \\
    \mathbf X_q^\star
    &=\mathbf X_q^{(\ell_{q,{\rm best}})},\\
    \mathbf W_{s,q}^\star
    &=\mathbf U_q\mathbf X_q^\star\mathbf U_q^H,\\
    \mathbf Q_q
    &=\widehat{\mathbf W}_{c,q}+\mathbf W_{s,q}^\star.
\end{aligned}
\label{eq:P2_group_final_covariances}
\end{equation}
Here \(\widehat{\mathbf W}_{c,q}\) is rank one by construction, while
\begin{equation}
    \operatorname{rank}(\mathbf W_{s,q}^\star)
    =
    \operatorname{rank}(\mathbf X_q^\star)
    \leq r_q.
    \label{eq:P2_group_sensing_rank}
\end{equation}
Let \(\tau_q^\star\) be the value of \(\tau_q\) at this best
feasible iteration. The group configuration is scheduled when the communication
and sensing updates are feasible and \(\tau_q^\star>0\) for all groups
containing active sensing cells.
For each scheduled group $q$, define
\begin{equation}
\begin{aligned}
    N_{s,q}&=\operatorname{rank}(\mathbf X_q^\star),
    &
    \mathbf X_q^\star&=\mathbf L_q\mathbf L_q^H,\\
    \mathbf L_q&\in\mathbb C^{r_q\times N_{s,q}},
    &
    1+N_{s,q}&\leq1+r_q\leq N_{\rm RF}.
\end{aligned}
\label{eq:thin_sensing_factor}
\end{equation}
In \rev{sensing slot} $q$, the signal model in
\Cref{subsec:commcentric_isac} is applied with $N_s=N_{s,q}$. The
columns of \(\mathbf U_q\mathbf L_q\) are used as
the dedicated sensing beams with orthogonal sensing waveforms. Thus,
the communication signal remains a single stream and \rev{the sensing-covariance rank does not exceed \(r_q\)}.
}

\section{\rev{Sensing-Cell Grouping, Prediction-Based Beam Updates, and Sensing Extraction}}
\label{sec:partition_sensing_update}

\subsection{\rev{Polar-Domain Transform Matrix and Selected Transmit Subspace}}
\label{subsec:cell_gram_subspace}

\begin{revision}
Each sensing cell \((i,b)\) has a representative position \(\bar{\mathbf p}_{i,b}\) and polar-grid indices \((k,s)\). The representative position determines the DT sensing-channel sample in \Cref{eq:polar_cell_dt_channels} and its sensing-response matrix for the beamforming constraints. For grouping, the polar-grid indices select the corresponding sampled near-field steering vector from the polar-domain transform matrix \cite{Cui2022XLNearField}. The weighted Gram matrix combines the inner products of these vectors with the DT channel-gain weights.

For a \rev{candidate sensing-cell group} $G\subseteq\mathcal B$,
index its cells by $\ell=1,\ldots,M_G$, where $M_G=|G|$ and cell $\ell$
corresponds to $(i_\ell,b_\ell)$. Its channel-gain weight is
\begin{equation}
    \varrho_\ell
    =\operatorname{tr}(\mathbf R_{i_\ell,b_\ell})
    =\|\mathbf H_{i_\ell,b_\ell}\|_F^2>0.
    \label{eq:cell_gain_weight}
\end{equation}

Let $(k_\ell,s_\ell)$ denote the polar-grid indices of cell $\ell$.
For a polar-domain sample $(k,s)$, define
\begin{equation}
    \theta_k=-1+\left(k+\frac{1}{2}\right)\Delta_\theta,
    \;
    \nu_s=s\Delta_\nu,
    \label{eq:polar_angle_distance_samples}
\end{equation}
and let the $n$-th ULA element be located at
\(x_n=(n-(N_t-1)/2)d_{\rm ant}\), \(n=0,\ldots,N_t-1\).
\roundTwo{We construct the group basis from samples of the transmit steering vector $\mathbf a_f=\mathbf g_f^*$ defined in \Cref{subsec:commcentric_isac}. At the carrier frequency, the Fresnel approximation gives}
\begin{equation}
    [\widetilde{\mathbf a}(k,s)]_n
    =\frac{1}{\sqrt{N_t}}
    \exp\!\left(
      j\frac{2\pi}{\lambda_c}x_n\theta_k
      -j\frac{\pi}{\lambda_c}x_n^2\nu_s
    \right).
    \label{eq:sampled_near_field_steering}
\end{equation}
Define the normalized element coordinate
\(\xi_n=(n-(N_t-1)/2)/N_t\), \(n=0,\ldots,N_t-1\).
Using $d_{\rm ant}=\lambda_c/2$ and the spacings in
\Cref{eq:polar_grid_spacing}, the inner product between samples with
index differences $(\Delta k,\Delta s)$ is stored as
\begin{equation}
    c_{N_t}(\Delta k,\Delta s)
    =\frac{1}{N_t}\sum_{n=0}^{N_t-1}
    \exp\!\left(
    j2\pi\Delta k\xi_n
    -j2\pi\beta_\Delta^2\Delta s\xi_n^2
    \right).
    \label{eq:complex_inner_product_table}
\end{equation}
The complex inner products in \Cref{eq:complex_inner_product_table} are exact for the finite-array Fresnel steering vectors in \Cref{eq:sampled_near_field_steering}, and their magnitudes give the pairwise column coherence. The numerical experiments cache these finite-array entries to construct the Gram matrices. \Cref{lem:small_gram_beams} and the subsequent eigenvector-recovery and power identities use these Gram matrices.

Let $\widetilde{\mathbf a}_\ell
=\widetilde{\mathbf a}(k_\ell,s_\ell)$. Define the group-specific
submatrix formed from the corresponding columns of the polar-domain
transform matrix and the channel-gain weight matrix as
\begin{equation}
    \widetilde{\mathbf A}_G
    =[\widetilde{\mathbf a}_1,\ldots,
      \widetilde{\mathbf a}_{M_G}],
    \;
    \mathbf D_G
    =\operatorname{diag}(\varrho_1,\ldots,\varrho_{M_G}).
    \label{eq:cell_steering_and_weights}
\end{equation}
The Gram matrix of the sampled near-field steering vectors and its
channel-gain-weighted form are
\begin{align}
    \mathbf C_G
    &=\widetilde{\mathbf A}_G^H\widetilde{\mathbf A}_G,
    &
    [\mathbf C_G]_{\ell h}
    &=c_{N_t}(k_h-k_\ell,s_h-s_\ell),
    \label{eq:complex_cell_gram}\\
    \mathbf K_G
    &=\mathbf D_G^{1/2}\mathbf C_G\mathbf D_G^{1/2}.
    \label{eq:weighted_cell_gram}
\end{align}
Thus, $\mathbf C_G$ and $\mathbf K_G$ are Hermitian positive
semidefinite, and all entries of $\mathbf K_G$ are obtained without
forming an $N_t\times N_t$ matrix.

\begin{lemma}
\label{lem:small_gram_beams}
Define
\begin{equation}
    \mathbf S_G
    =\widetilde{\mathbf A}_G\mathbf D_G
     \widetilde{\mathbf A}_G^H.
    \label{eq:array_domain_cell_matrix}
\end{equation}
Then $\mathbf S_G$ and $\mathbf K_G$ have the same positive
eigenvalues. If
$\mathbf K_G\mathbf v_m=\lambda_m\mathbf v_m$ with $\lambda_m>0$
and orthonormal $\{\mathbf v_m\}$, then
\begin{equation}
    \mathbf u_m
    =\frac{\widetilde{\mathbf A}_G\mathbf D_G^{1/2}\mathbf v_m}
           {\sqrt{\lambda_m}}
    \label{eq:array_eigenvector_recovery}
\end{equation}
is a unit-norm eigenvector of $\mathbf S_G$, and
\begin{equation}
    \varrho_\ell
    \left|\widetilde{\mathbf a}_\ell^H\mathbf u_m\right|^2
    =\lambda_m|v_{\ell m}|^2.
    \label{eq:cell_eigenvector_gain_identity}
\end{equation}
\end{lemma}

Let $\mathbf B_G=\widetilde{\mathbf A}_G\mathbf D_G^{1/2}$. Since $\mathbf S_G=\mathbf B_G\mathbf B_G^H$ and $\mathbf K_G=\mathbf B_G^H\mathbf B_G$, the two matrices have the same positive eigenvalues, and \Cref{eq:array_eigenvector_recovery} gives the corresponding orthonormal eigenvectors of $\mathbf S_G$. Moreover, $\mathbf K_G\mathbf v_m=\lambda_m\mathbf v_m$ and $\mathbf D_G\succ\mathbf0$ give
\(
\widetilde{\mathbf a}_\ell^H\mathbf u_m
=\sqrt{\lambda_m/\varrho_\ell}\,v_{\ell m}
\),
which establishes \Cref{eq:cell_eigenvector_gain_identity}.

Order the eigenvalues as
$\lambda_1\geq\lambda_2\geq\cdots\geq0$. For a numerical tolerance
$\epsilon_{\rm eig}\in(0,1)$, the effective rank computed before
applying the prescribed sensing-rank limit is
\begin{equation}
    r_G
    =
    \left|\{m:\lambda_m\geq
    \epsilon_{\rm eig}\lambda_1\}\right|,
    \label{eq:retained_dimension}
\end{equation}
\rev{Under the proposed subspace-selection rule, a candidate group satisfies
the sensing-rank limit when \(r_G\leq r_{\max}\).}
For \rev{a group satisfying this rank limit}, define
\(
\mathbf U_G=[\mathbf u_1,\ldots,\mathbf u_{r_G}].
\)
Its columns form an orthonormal basis for the selected transmit
subspace. \Cref{app:regional_spectral_concentration} relates the
uncertainty-region spans and polar sampling to the spectral concentration
of $\mathbf S_G$, giving conditions under which its leading eigenvectors provide an
accurate low-dimensional approximation. It gives sufficient conditions
for $r_G\leq r_{\max}$.
\end{revision}

\subsection{\rev{Normalized Probing Power}}
\label{subsec:maxmin_gain}
\label{subsec:projection_power_bounds}

\begin{revision}
The sensing-rank constraint limits the dimension of the selected transmit
subspace. Grouping must also account for the power required to illuminate
its assigned cells. For a candidate group $G$ satisfying $r_G\leq r_{\max}$,
we estimate this requirement at the same weighted sensing-response level
by allocating power along the eigenvectors in $\mathbf U_G$:
\begin{equation}
\begin{aligned}
    L_G=\min_{\mathbf x_G\geq\mathbf0}\;
    &\mathbf1^T\mathbf x_G\\
    \mathrm{s.t.}\;
    &\sum_{m=1}^{r_G}x_{G,m}\lambda_m|v_{\ell m}|^2\geq1,
      \; \ell=1,\ldots,M_G.
\end{aligned}
\label{prob:maxmin_power_allocation}
\end{equation}
Here $x_{G,m}$ is the normalized power allocated along $\mathbf u_m$,
and $L_G$ is the minimum total normalized power providing unit weighted
sensing response at every cell. This estimate guides candidate cell
assignments during grouping, subject to the limit
\(L_G\leq L_{\max}\), where \(L_{\max}>0\).
\Cref{app:group_projection_power} bounds $L_G$ from above and below
using sensing rank and cell projection loss.
After grouping,
$\mathcal P_{2\rm B}$ optimizes the communication power and sensing
covariance using the DT-generated channel samples. The guarantees in Appendices~B and~C apply to the weighted-steering model used for grouping. Feasibility with the DT-generated channel samples and the communication constraints is determined by solving $\mathcal P_{2\rm A}$ and $\mathcal P_{2\rm B}$.
\end{revision}

\subsection{\rev{Min--Max Normalized Probing Power and Adaptive Group Count}}
\label{subsec:greedy_grouping}

\begin{revision}
\rev{Each sensing cell is identified by an object ID and polar-cell indices.}
Cells of the same object may be placed in different groups and sensed
in different \rev{sensing slots}. The object ID is kept during grouping,
and measurements from all slots are combined for the PMBM tracking update.

Grouping divides the sensing cells into groups, each assigned to one sensing slot and using \rev{a low-dimensional selected transmit subspace to cover its cells}. \rev{For a fixed group count $Q$, the grouping objective is to minimize the largest $L_G$ across the groups subject to their rank and power limits.} \rev{The sensing-cell grouping problem} is
\begin{subequations}
\label{prob:fixed_q_grouping}
\label{prob:rank_partition}
\begin{align}
    \min_{\{G_q\}_{q=1}^{Q}}\;
    &\max_{q=1,\ldots,Q}L_{G_q}
    \label{prob:fixed_q_grouping_obj}\\
    \mathrm{s.t.}\;
    &\bigcup_{q=1}^{Q}G_q=\mathcal B,
    \label{prob:fixed_q_grouping_cover}\\
    &G_q\cap G_{q'}=\emptyset,
      \; q\neq q',
    \label{prob:fixed_q_grouping_disjoint}
    \\
    &r_{G_q}\leq r_{\max},\;
      L_{G_q}\leq L_{\max},
      \; q=1,\ldots,Q.
    \label{prob:fixed_q_grouping_positive}
\end{align}
\end{subequations}
Here, $r_{G_q}$ is the effective rank in
\Cref{eq:retained_dimension}; the inequalities represent the
prescribed sensing-rank and \rev{normalized probing power limits}.

For the \rev{groups containing one cell each}, let $\pi$ denote the ordering
\begin{equation}
L_{\{\pi(1)\}}\geq L_{\{\pi(2)\}}\geq\cdots
\geq L_{\{\pi(J)\}}.
\label{eq:singleton_load_order}
\end{equation}
We use the following fixed-$Q$ greedy construction.
\begin{enumerate}
    \item \rev{Verify that every group containing one cell satisfies the sensing-rank
    and normalized probing-power constraints, then initialize the groups as}
    $G_q=\{\pi(q)\}$,
    $q=1,\ldots,Q$.
    \item Process $\pi(Q+1),\ldots,\pi(J)$ in that order and
    tentatively insert the current cell into each group. Reject every
    insertion violating the sensing-rank or \rev{normalized probing power} constraint.
    \item Among the remaining insertions, select the one minimizing the
    resulting maximum \rev{normalized probing power}, \rev{choosing the group with the lowest index if several groups give the same value}.
\end{enumerate}

\rev{Return a fixed-$Q$ partition only after all cells have been assigned
and the sensing-rank and normalized probing-power constraints have been
verified for every completed group.}
The adaptive rule tests $Q=1,2,\ldots,\min\{Q_{\max},J\}$ and selects
the first $Q$ for which the greedy construction succeeds. We refer to
this value as the \rev{group count selected by the greedy algorithm}.

For a candidate group with $M_G$ cells, constructing $\mathbf K_G$
requires $O(M_G^2)$ table accesses and arithmetic operations. The
effective-rank test uses \rev{all eigenvalues} of the
$M_G\times M_G$ Hermitian Gram matrix and therefore has worst-case
order $O(M_G^3)$. Let
$C_{\rm LP}(m,r)$ denote the cost of solving the \rev{normalized probing power} linear program (LP) with
$m$ cell inequalities and $r$ nonnegative power variables. After
sorting the $J$ cells in $O(J\log J)$ time, the greedy procedure tests
$Q(J-Q)$ candidate insertions. For groups whose assigned cells do not change,
the effective ranks and normalized probing powers can be stored and reused.
If $m_{q,t}$ is the affected group size in candidate $(q,t)$,
the total grouping cost is
\begin{equation}
O\!\left(
J\log J+
\sum_{t=Q+1}^{J}\sum_{q=1}^{Q}
\left[m_{q,t}^3
+C_{\rm LP}(m_{q,t},r_{\max})\right]
\right).
\label{eq:greedy_grouping_complexity}
\end{equation}
One conservative upper bound is
\begin{equation}
O\!\big(J\log J+Q(J-Q)[J^3+C_{\rm LP}(J,r_{\max})]\big).
\label{eq:greedy_grouping_complexity_bound}
\end{equation}
The \rev{array-domain eigenvectors} in
\Cref{eq:array_eigenvector_recovery} are formed only for the final groups,
with cost $O(N_tM_Gr_G)$ for group $G$.

Computation is reduced in \rev{the sensing-cell grouping stage} and by
optimizing the $r_q\times r_q$ sensing covariance matrix $\mathbf X_q$
in $\mathcal P_{2\rm B}$. These reductions are most effective when $M_G$
and $r_q$ are small relative to $N_t$. The communication subproblem
$\mathcal P_{2\rm A}$ remains an SDP with a covariance variable
$\mathbf W_c$ of dimension $N_t\times N_t$.

After grouping, the \rev{communication-first transmit beamforming} in
\Cref{subsec:comm_first_rank_separated} is executed once per \rev{sensing slot}. The robust communication constraints over $\mathcal C_u$
apply in every \rev{sensing slot}, and the sensing constraints in \rev{sensing slot}
$q$ are restricted to the cells in $G_q$.
\end{revision}

\subsection{\rev{Prediction-Based Beam Updates}}
\label{subsec:predictive_beam_update}

{\color{black}
The BS determines whether the current sensing-cell groups, transmit subspaces,
and beam designs can meet the communication and sensing requirements
at the predicted UE and object states in the next sensing cycle. In the closed-loop setting, let $k$ index sensing
cycles and $q$ index the sensing slots within a cycle. Cycle $k$ contains
$Q_k$ sensing-cell groups, each probed in one sensing slot of fixed
duration $T_{\rm p}$. The cycle duration is
\(T_{\rm cycle,k}=Q_kT_{\rm p}\).
The group count may vary between cycles. Increasing $Q_k$ can reduce
the effective rank and normalized probing power per group while lengthening
the sensing cycle. The bound $Q_{\max}$ therefore also limits the cycle duration.
Let $\mathbf W_{c,q,k}$ and $\mathbf W_{s,q,k}$ denote the scheduled
covariances for sensing slot $q$ in cycle $k$.
When beams are redesigned, these covariances are obtained from
\Cref{eq:P2_group_final_covariances}.

For sensing, we maintain a reference cell set for constructing
the sensing-cell groups and selected transmit subspaces, and an
active cell set containing the cells on which the current beam
design imposes sensing-power constraints. Let $t_{\rm f}$ denote the most
recent time at which the groups and transmit subspaces were reconstructed,
and let $t_{\rm b}$ denote the most recent time at which the beams were
redesigned. For a prediction starting time $t$, let
$\widehat{\mathcal B}(t+\delta\mid t)$ denote the object--cell pairs
obtained by propagating the tracked object states to $t+\delta$.
We use $\mathcal T_{\rm ref}$ for prediction over a longer time period
and $\mathcal T_{\rm cov}\subset\mathcal T_{\rm ref}$ for a shorter time
period. In both cases, we also consider the sensing cells at the prediction
starting time. The reference cell set is the union of the predicted
sensing-cell sets over the longer time period:
\begin{equation}
    \mathcal B_k^{\rm ref}
    =\bigcup_{\delta\in\mathcal T_{\rm ref}}
      \widehat{\mathcal B}(t_{\rm f}+\delta\mid t_{\rm f}),
    \label{eq:reference_exact_support}
\end{equation}
The active cell set contains the cells predicted over the shorter time
period that also belong to the reference cell set:
\begin{equation}
    \mathcal B_k^{\rm cov}
    =\mathcal B_k^{\rm ref}\cap
      \bigcup_{\delta\in\mathcal T_{\rm cov}}
      \widehat{\mathcal B}(t_{\rm b}+\delta\mid t_{\rm b}).
    \label{eq:beam_coverage_envelope}
\end{equation}
Both sets retain the object identifiers and polar-cell indices.
The reference cell set, its DT sensing-channel samples, groups, effective
ranks, and selected transmit subspaces are retained until the next group
and subspace reconstruction. Grouping is performed over
$\mathcal B_k^{\rm ref}$, while the sensing constraints in
$\mathcal P_{2\rm B}$ are imposed on $G_q\cap\mathcal B_k^{\rm cov}$.
If this intersection is empty, we set $\tau_q=0$ and impose only the
communication and power constraints. The reference cell set includes
cells predicted to be occupied between group reconstructions,
while the active cell set concentrates sensing power on near-term
predicted cells.

At the end of sensing cycle $k$, the tracker predicts the UE uncertainty
region and environmental-object states for sensing cycle $k+1$.
Let $\widehat{\mathcal X}_{k+1|k}$ denote the predicted dynamic DT state,
and let $\widehat{\mathcal B}_{k+1|k}$ denote the object--cell pairs
obtained from the predicted object uncertainty regions at the next update
decision. We sample the predicted UE uncertainty region to obtain the polar-cell set
$\mathcal C_{u,k+1|k}$ and its representative positions
$\bar{\mathbf p}_{u,b,k+1|k}$. The DT generates the one-step-ahead
communication-channel samples as
\begin{equation}
\widehat{\mathbf h}_{u,b,k+1|k}
=\Phi_{\rm c}\!\left(
\bar{\mathbf p}_{u,b,k+1|k};
\mathcal D_0,\widehat{\mathcal X}_{k+1|k}\right),
\quad b\in\mathcal C_{u,k+1|k}.
\label{eq:predicted_dt_comm_channel}
\end{equation}
Using the beamformers currently applied in sensing cycle $k$, define
the predicted communication SINR under beam reuse as
\begin{equation}
\widehat\Gamma_{u,b,q,k+1|k}
=
\frac{
\widehat{\mathbf h}_{u,b,k+1|k}^{H}
\mathbf W_{c,q,k}
\widehat{\mathbf h}_{u,b,k+1|k}
}{
\widehat{\mathbf h}_{u,b,k+1|k}^{H}
\mathbf W_{s,q,k}
\widehat{\mathbf h}_{u,b,k+1|k}
+\sigma_u^2
},
\label{eq:predicted_reuse_sinr}
\end{equation}
and its worst value over predicted UE samples and existing groups as
\begin{equation}
\widehat\Gamma_{\min,k+1|k}
=
\min_{\substack{b\in\mathcal C_{u,k+1|k}\\q=1,\ldots,Q_k}}
\widehat\Gamma_{u,b,q,k+1|k}.
\label{eq:predicted_reuse_rate}
\end{equation}

The BS compares the predicted sensing cells with the reference cell set
$\mathcal B_k^{\rm ref}$ and the active cell set $\mathcal B_k^{\rm cov}$.
The reference set is used to construct the sensing-cell groups and their
transmit subspaces; the active set specifies the cells subject to
sensing-power constraints in the current beam design.
The BS also evaluates the predicted communication SINR under beam reuse.
The event for the reference cell set is
\begin{equation}
    \mathcal E_{\rm s}(k)
    =\{\widehat{\mathcal B}_{k+1|k}
       \nsubseteq\mathcal B_k^{\rm ref}\},
    \label{eq:sensing_update_event}
\end{equation}
the event for the active cell set is
\begin{equation}
    \mathcal E_{\rm b}(k)
    =\{\widehat{\mathcal B}_{k+1|k}
       \nsubseteq\mathcal B_k^{\rm cov}\},
    \label{eq:beam_coverage_update_event}
\end{equation}
and the communication event is
\begin{equation}
    \mathcal E_{\rm c}(k)
    =\{\widehat\Gamma_{\min,k+1|k}<\Gamma_{\min}\}.
    \label{eq:comm_update_event}
\end{equation}
\rev{Let $\mathcal E_{\rm d}(k)$ denote a confirmed track-deletion event.
When this event occurs, the deleted object's cell pairs are removed from the active
cell set and its sensing-power constraints are removed.}
If $\mathcal E_{\rm s}(k)$ occurs, a full update recomputes both
sensing-cell sets, generates DT channel samples using the predicted states,
reconstructs the groups and transmit subspaces, and reruns
$\mathcal P_{2\rm A}$ and $\mathcal P_{2\rm B}$. Both prediction starting
times $t_{\rm f}$ and $t_{\rm b}$ are reset to this update time.

Otherwise, the BS reoptimizes the beams if any of $\mathcal E_{\rm b}(k)$, $\mathcal E_{\rm c}(k)$,
or \rev{$\mathcal E_{\rm d}(k)$} occurs. The reference cell set,
groups, transmit subspaces, and stored DT sensing-channel samples are
retained \rev{until the next full update}. The active cell set is updated within the reference cell set,
and $\mathcal P_{2\rm A}$ and $\mathcal P_{2\rm B}$ are rerun using predicted
communication-channel samples and the stored sensing-channel samples
associated with the active cell set. This updates $t_{\rm b}$ while
retaining $t_{\rm f}$. If beamforming reoptimization is infeasible, the BS performs a
full update. When none of these events occurs, the BS reuses
the current design and retains both cell sets and their prediction starting
times.
}

\begin{figure*}[!t]
\centering
\color{black}
\resizebox{0.9\textwidth}{!}{%
\begin{tikzpicture}[
  font=\fontsize{9}{10.8}\selectfont,
  block/.style={draw=black,rounded corners=1.5pt,line width=.65pt,
    fill=white,text=black,align=center,text width=4.1cm,minimum height=1.8cm,
    inner xsep=5pt,inner ysep=6pt},
  action/.style={block,text width=4.6cm,minimum height=1.95cm,fill=white},
  flow/.style={-{Stealth[length=1.8mm,width=1.4mm]},line width=.7pt,draw=black},
  link/.style={line width=.7pt,draw=black},
  payload/.style={text=black,font=\fontsize{8.5}{10}\selectfont,fill=white,inner sep=2pt}
]
\node[block] (track) at (0,0) {
  {\bfseries Tracking and DT state update}\\[3pt]
  Point-cloud object tracking\\
  Updated UE and object states
};
\node[block] (predict) at (0,-2.55) {
  {\bfseries Prediction and polar sampling}\\[3pt]
  UE and object uncertainty regions\\
  DT communication channels
};
\node[block,text width=2.7cm,minimum height=1.8cm] (decision) at (4.7,-2.55) {
  {\bfseries Prediction-based\\update decision}\\[3pt]
  Predicted sensing cells\\and SINR
};
\node[action] (full) at (9.65,0) {
  {\bfseries Full update}\\[3pt]
  Generate DT sensing channels\\
  Group cells under rank and power limits\\
  New subspaces and beam designs
};
\node[action] (reopt) at (9.65,-2.55) {
  {\bfseries Beamforming reoptimization}\\[3pt]
  Retain groups and subspaces\\
  Use stored DT sensing channels\\
  Reoptimize beam designs
};
\node[action] (reuse) at (9.65,-5.1) {
  {\bfseries Beam reuse}\\[3pt]
  Apply the current beam designs
};
\node[block,text width=3.1cm,minimum height=1.95cm] (probe) at (14.5,-2.55) {
  {\bfseries Sequential ISAC sensing}\\[3pt]
  Communication and\\sensing measurements
};
\draw[flow] (track) -- node[payload,right] {Updated DT states} (predict);
\draw[flow] (predict) -- (decision);
\coordinate (branch) at (6.65,-2.55);
\draw[link] (decision.east) -- (branch);
\draw[flow] (branch) |- (full.west);
\draw[flow] (branch) -- (reopt.west);
\draw[flow] (branch) |- (reuse.west);
\coordinate (merge) at (12.45,-2.55);
\draw[link] (full.east) -- (12.45,0) -- (merge);
\draw[link] (reopt.east) -- (merge);
\draw[link] (reuse.east) -- (12.45,-5.1) -- (merge);
\draw[flow] (merge) -- (probe.west);
\draw[flow] (probe.north) -- (14.5,1.75)
  -- node[payload,above] {Sensing measurements and point cloud} (0,1.75)
  -- (track.north);
\end{tikzpicture}%
}
\color{black}
\captionsetup{labelfont+={color=black},textfont+={color=black}}
\caption{Dynamic DT maintenance through point-cloud tracking, DT channel prediction, adaptive design updates, and \rev{sequential ISAC sensing}.}
\label{fig:framework}
\end{figure*}
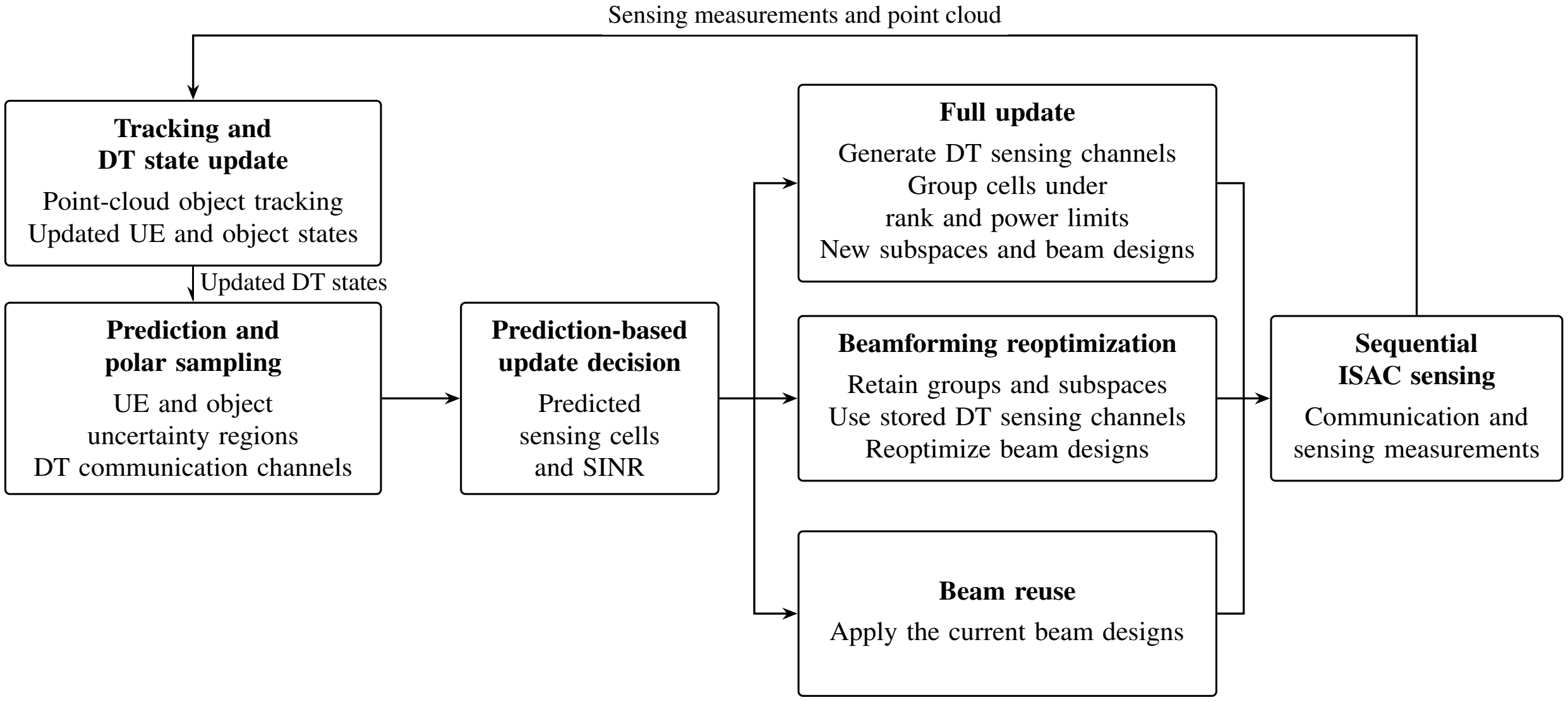

\subsection{Sensing Extraction and Closed-Loop Operation}
\label{subsec:sensing_extraction_closed_loop}

{\color{black}
\roundTwo{Let $f_j$ be the RF frequency of subcarrier $j$ and $t_\ell$ the time of OFDM symbol $\ell$. We express the transmit sample $\mathbf x_{j,\ell}$ and the DT sensing channels $\mathbf H_{i,j,\ell}$ following the convention in \Cref{subsec:commcentric_isac}. After OFDM demodulation, the received array sample is}
\(
 \mathbf y_{j,\ell}^{\rm s}
 =\sum_{i\in\mathcal I}\mathbf H_{i,j,\ell}\mathbf x_{j,\ell}
   +\mathbf n_{j,\ell}^{\rm s}
\),
where $\mathbf n_{j,\ell}^{\rm s}$ is receiver noise.

For a range hypothesis $r$ and direction-cosine hypothesis $\theta$,
using the polar coordinates defined in
\Cref{subsec:semi_infinite_and_polar_sdr}, the element distance is
\begin{equation}
    r^{(n)}(r,\theta)
    =\sqrt{r^2+x_n^2-2rx_n\theta}.
    \label{eq:nf_element_distance_partition}
\end{equation}
The analytical normalized receive steering vector is
\begin{equation}
    \roundTwo{[\mathbf g_{f_j}(r,\theta)]_n
    =\frac{1}{\sqrt{N_t}}
    \exp\!\left[
    \mathrm j\frac{2\pi f_j}{c}
    \bigl(r^{(n)}(r,\theta)-r\bigr)
    \right],}
    \label{eq:nf_steering_partition}
\end{equation}
where $c$ is the propagation speed.
\roundTwo{For geometric matching, a reciprocal monostatic path has a spatial response proportional to $\mathbf g_{f_j}\mathbf g_{f_j}^T=\mathbf g_{f_j}\mathbf a_{f_j}^H$. Omitting the arguments $(r,\theta)$ for brevity, we write the geometric transmit matching factor and the matched-filter output as}
\[
\roundTwo{\begin{aligned}
 \chi_{j,\ell}
 &=\mathbf g_{f_j}^T\mathbf x_{j,\ell}
   =\mathbf a_{f_j}^H\mathbf x_{j,\ell},\\
 z_{j,\ell}
 &=\chi_{j,\ell}^*\mathbf g_{f_j}^H\mathbf y_{j,\ell}^{\rm s}.
\end{aligned}}
\]
\roundTwo{A path with round-trip delay $2r/c$ and Doppler shift $f_d$ (positive for an approaching object) contributes the phase factor $e^{\mathrm j4\pi f_jr/c}e^{-\mathrm j2\pi f_dt_\ell}$.}
For $\sum_{j,\ell}|\chi_{j,\ell}(r,\theta)|^2>0$, range--Doppler
matching gives the normalized spectrum
\begin{equation}
    \mathcal A(r,\theta,f_d)
    =
    \frac{\left|\sum_{j,\ell}z_{j,\ell}(r,\theta)
    \roundTwo{e^{-\mathrm j4\pi f_jr/c}e^{\mathrm j2\pi f_dt_\ell}}\right|^2}
    {\sum_{j,\ell}|\chi_{j,\ell}(r,\theta)|^2}.
    \label{eq:nf_angle_mf}
\end{equation}
For each range--Doppler pair $(r,f_d)$, the receiver applies
two-way delay and Doppler phase compensation to $z_{j,\ell}(r,\theta)$, then
coherently sums the compensated outputs over subcarriers and OFDM symbols. Evaluating this spectrum over
the range, direction-cosine, and Doppler hypotheses gives the
range--Doppler--angle map.
Within each coherent processing block, we assume that the receive steering
vector at each subcarrier and the Doppler frequency of each path remain
approximately constant. We neglect Doppler phase differences across array
elements and subcarriers.
The resulting peaks are converted into a point cloud, clustered into
measurement cells for extended objects, and passed to the PMBM-GGIW
tracker to update object existence, center uncertainty, extent,
and measurement association.
}

{\color{black}
In sensing cycle $k$, the BS senses the $Q_k$ groups one after another.
Each group occupies one slot of duration $T_{\rm p}$.
In every slot, the BS transmits one communication stream to the UE
together with the sensing waveforms for that group.
After all slots are completed, the sensing receiver combines the measurements,
extracts the range--Doppler--angle point cloud, and updates the
PMBM-GGIW posterior.
The tracker predicts the UE uncertainty region and object states
for sensing cycle $k+1$.
The predicted sensing cells and communication SINR determine the
update action according to \Cref{subsec:predictive_beam_update}.
}

\rev{\Cref{fig:framework} summarizes the closed-loop operation and the prediction-based decisions for beam reuse, beamforming reoptimization, and full updates.}

\begin{revision}
\section{Simulation Results}
\label{sec:simulation_results}

This section evaluates sensing-cell grouping, robustness to position prediction errors, and dynamic DT maintenance under motion and line-of-sight (LoS) blockage. Unless stated otherwise, the BS uses \(N_t=256\) half-wavelength-spaced antennas at \(28\,\mathrm{GHz}\), a total transmit-power limit of \(10\,\mathrm W\), and communication receiver noise power \(\sigma_u^2=4\times10^{-10}\,\mathrm W\). Each group occupies a sensing slot of \(T_{\rm p}=0.05\,\mathrm s\). The OFDM configuration uses \(1024\) subcarriers and \(512\) OFDM symbols, with \(960\,\mathrm{kHz}\) subcarrier spacing and \(983.04\,\mathrm{MHz}\) occupied bandwidth. Polar sampling uses \(\beta_\Delta=0.6\), and subspace selection uses \(\epsilon_{\rm eig}=10^{-3}\). The remaining settings are given in each experiment.

The beamforming subproblems are solved in CVXPY using CLARABEL and SCS. The sensing-response matrices are normalized as \(\mathbf R_b=\widetilde{\mathbf R}_b/\operatorname{tr}(\widetilde{\mathbf R}_{\rm ref})\), where \(\widetilde{\mathbf R}_b\) is the unnormalized RT response and \(\widetilde{\mathbf R}_{\rm ref}\) is a fixed reference response. All methods use the same reference-normalization rule, preserving relative path loss and multipath structure.

\subsection{\rev{Sensing-Cell Grouping Evaluation}}
\label{subsec:sim_partition}

We first test whether sensing-cell grouping can reduce transmit-subspace dimensions and beam-design time while maintaining sensing coverage. The setup contains one UE and eight sensing objects. The uncertainty coefficient \(\kappa\in\{0.75,1.0,1.25,1.5\}\) scales the object uncertainty regions around the estimated centers. We consider \(Q\in\{3,5\}\), with one sensing slot assigned to each group, to examine the effect of distributing coverage across more slots.

The proposed grouping seeks to minimize the largest \(L_G\) subject to the group rank and normalized probing-power limits. This experiment uses \(N_{\rm RF}=256\), \(r_{\max}=255\), and \(L_{\max}=10^{12}\). These rank and power limits do not restrict grouping in this experiment. The \emph{Geometry} baseline groups representative positions using standardized continuous polar coordinates, adapting location-based grouping \cite{Pjanic2024LocationHeadingGrouping}. The \emph{JSDM-Cov} baseline uses squared normalized Fresnel steering correlations as a similarity measure, following the covariance-based grouping principle of JSDM \cite{Adhikary2013JSDM}. The \emph{No grouping} baseline imposes sensing constraints on the complete sensing-cell set in every slot, using the same \(Q\) slots, to assess the benefit of partitioning the coverage task. All methods use the same representative positions and beamforming implementation.

The \rev{coefficient of variation of the group ranks} is
\begin{equation}
\begin{aligned}
    \mathrm{CV}_{\rm rank}
    &=\frac{\sqrt{Q^{-1}\sum_{q=1}^{Q}(r_q-\bar r)^2}}{\bar r},\\
    \bar r&=Q^{-1}\sum_{q=1}^{Q}r_q.
\end{aligned}
\label{eq:sim_rank_cv}
\end{equation}
A smaller value indicates more balanced group
ranks. We also report the \rev{maximum group rank} \(\max_q r_q\).
Both metrics describe the \rev{selected transmit subspaces}. The \rev{\emph{No grouping}}
baseline has identical ranks in all slots and hence \rev{zero group rank CV};
the figures compare the three \rev{grouping methods}, while the \rev{beam-design-time
table} also includes this baseline.

To evaluate the weakest sensing response, let
\(\mathcal B^{\rm eval}\)
\rev{denote the set of sampled positions within the true object regions}.
The \emph{minimum sensing gain} for a trial is defined as
\begin{equation}
    g_{\min}=\min_{b\in\mathcal B^{\rm eval}}
    \max_{q=1,\ldots,Q}
    \operatorname{tr}(\mathbf R_b\mathbf Q_q).
\label{eq:sim_minimum_sensing_gain}
\end{equation}
where \(\mathbf Q_q\) is the total transmit covariance in sensing slot
\(q\), and \(\mathbf R_b\) is the
\rev{sensing-response matrix constructed from the sensing channel
at evaluation sample position \(b\)}.
\rev{For each evaluation position, we take the strongest response over the \(Q\) sensing slots
and then the minimum over \(\mathcal B^{\rm eval}\). A larger \(g_{\min}\) therefore
indicates a stronger sensing response at the weakest evaluated position}.

\Cref{fig:partition_rank_balance_allq,fig:partition_mean_gain_allq,fig:partition_max_rank_allq}
show the aggregate curves for the two group counts. The sweep averages
reported below give equal weight to the four displayed values of
\(\kappa\).

\begin{figure}[t]
\color{black}
\captionsetup{labelfont+={color=black},textfont+={color=black}}
    \centering
    \includegraphics[width=0.8\columnwidth]{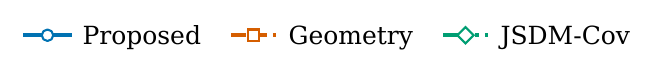}\par
    \subfloat[\(Q=3\)\label{fig:partition_rank_balance_q3}]{%
        \includegraphics[width=0.8\columnwidth]{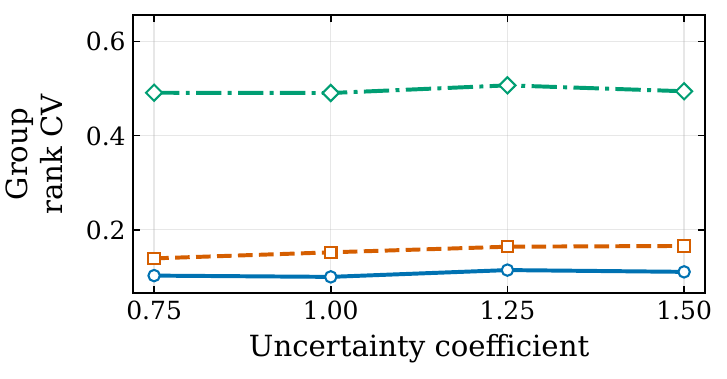}}%
    \par\vspace{2pt}
    \subfloat[\(Q=5\)\label{fig:partition_rank_balance_q5}]{%
        \includegraphics[width=0.8\columnwidth]{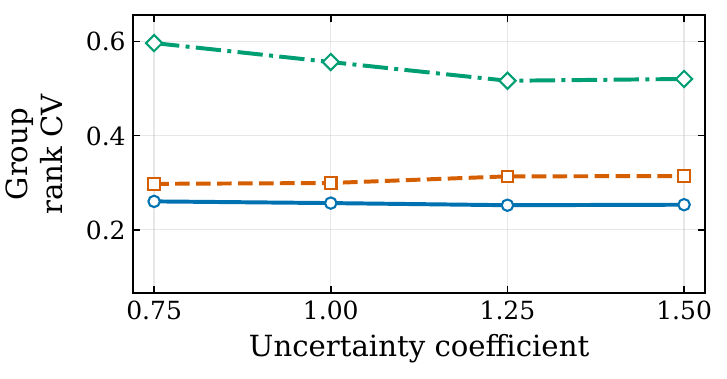}}
    \caption{\rev{Group rank CV} under different uncertainty coefficients.}
    \label{fig:partition_rank_balance_allq}
\end{figure}

\begin{figure}[t]
\color{black}
\captionsetup{labelfont+={color=black},textfont+={color=black}}
    \centering
    \includegraphics[width=0.8\columnwidth]{pics/p1_shared_legend.pdf}\par
    \subfloat[\(Q=3\)\label{fig:partition_minimum_gain_q3}]{%
        \includegraphics[width=0.8\columnwidth]{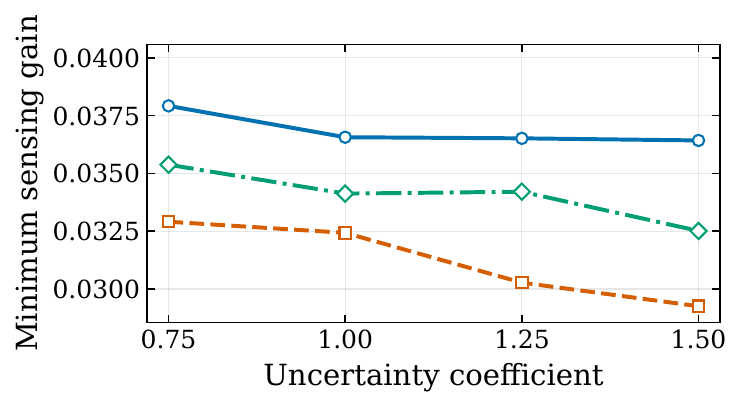}}%
    \par\vspace{2pt}
    \subfloat[\(Q=5\)\label{fig:partition_minimum_gain_q5}]{%
        \includegraphics[width=0.8\columnwidth]{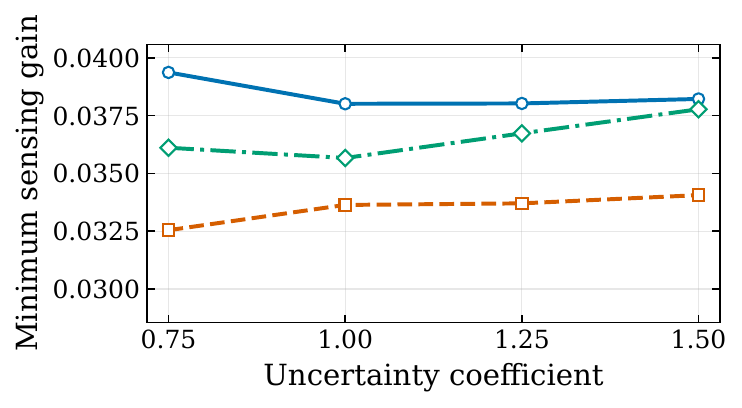}}
    \caption{Minimum sensing gain under different uncertainty coefficients.}
    \label{fig:partition_mean_gain_allq}
\end{figure}

\begin{figure}[t]
\color{black}
\captionsetup{labelfont+={color=black},textfont+={color=black}}
    \centering
    \includegraphics[width=0.8\columnwidth]{pics/p1_shared_legend.pdf}\par
    \subfloat[\(Q=3\)\label{fig:partition_max_rank_q3}]{%
        \includegraphics[width=0.8\columnwidth]{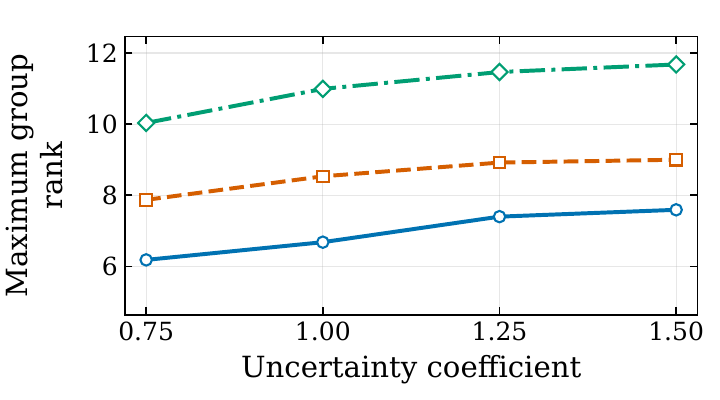}}%
    \par\vspace{2pt}
    \subfloat[\(Q=5\)\label{fig:partition_max_rank_q5}]{%
        \includegraphics[width=0.8\columnwidth]{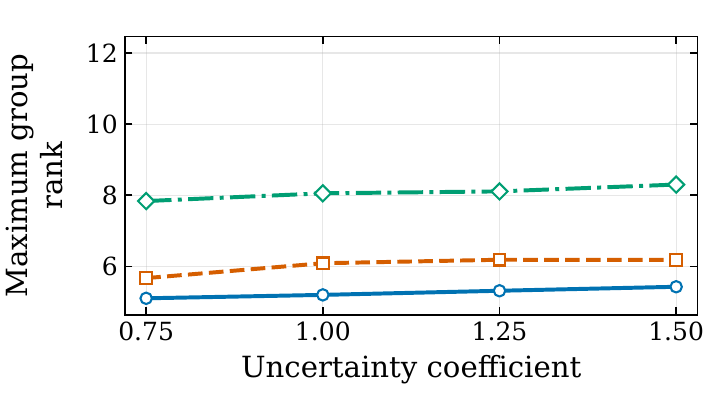}}
    \caption{\rev{Maximum group rank} under different uncertainty coefficients.}
    \label{fig:partition_max_rank_allq}
\end{figure}

In \Cref{fig:partition_rank_balance_allq}, the proposed method has the lowest group rank CV among the three grouping methods at every displayed uncertainty coefficient. Its sweep-averaged CV is 0.1070 for \(Q=3\) and 0.2557 for \(Q=5\), giving reductions of 31.1\% and 16.5\% relative to \emph{Geometry}, and 78.4\% and 53.3\% relative to \emph{JSDM-Cov}. The proposed method also has the smallest maximum group rank in \Cref{fig:partition_max_rank_allq}, with sweep-averaged values of 6.965 for \(Q=3\) and 5.262 for \(Q=5\). These values are 36.9\% and 34.8\% lower than those of \emph{JSDM-Cov}, respectively. Thus, geometric proximity or steering correlation alone yields larger and less balanced group dimensions in this experiment.

\Cref{fig:partition_mean_gain_allq} shows that these smaller subspaces also provide the highest minimum sensing gain throughout the sweep. The average gains are 0.03686 and 0.03841 for \(Q=3\) and \(Q=5\), exceeding \emph{Geometry} by 18.1\% and 14.7\%, and \emph{JSDM-Cov} by 8.2\% and 5.0\%. Accounting for the probing-power requirement during grouping therefore improves the weakest sensing response while reducing group dimensions.

\begin{table}[t]
\color{black}
\captionsetup{labelfont+={color=black},textfont+={color=black}}
\centering
\caption{\rev{Beam-design time (s).}}
\label{tab:p1-runtime}
\small
\setlength{\tabcolsep}{6pt}
\begin{tabular}{lcc}
\toprule
Method & \(Q=3\) & \(Q=5\) \\
\midrule
Proposed & 2.727 & 4.279 \\
Geometry & 4.760 & 6.286 \\
JSDM-Cov & 4.185 & 5.427 \\
\rev{No grouping} & 17.816 & 29.615 \\
\bottomrule
\end{tabular}
\end{table}

\Cref{tab:p1-runtime} reports the beam-design time for grouping and beamforming, averaged over the four uncertainty settings \(\kappa\in\{0.75,1.0,1.25,1.5\}\). The timings were measured on a Linux CPU node with an Intel Xeon Gold~6330 processor at \(2\,\mathrm{GHz}\). The design stage uses precomputed sensing channels and includes retrieval of stored sensing-channel samples, sensing-response matrix construction, optimization, and covariance construction; RT channel generation and subsequent performance evaluation are excluded. The proposed method reduces the reported time relative to \emph{Geometry} by 42.7\% and 31.9\%, relative to \emph{JSDM-Cov} by 34.8\% and 21.2\%, and relative to \emph{No grouping} by 84.7\% and 85.6\%, for \(Q=3\) and \(Q=5\), respectively. These time savings are consistent with the smaller selected transmit subspaces.
\(\mathcal P_{2\rm B}\) optimizes the \(r_q\times r_q\) sensing covariance matrix \(\mathbf X_q\).

\subsection{Robust Sampling and Beamforming Comparison}
\label{subsec:sim_sampling_optimization}

We next test robustness to position prediction errors without sensing-cell grouping, using one UE and one sensing object. The communication SINR threshold is \(18\)~dB, and the object and UE uncertainty radii are fixed. The normalized object-center offset \(f\) ranges from the predicted center at \(f=0\) to the uncertainty-region boundary at \(f=1\); the UE displacement increases proportionally with \(f\). Each point averages \(500\) Monte Carlo trials.

The proposed method uses the column-coherence-based polar sampling in \Cref{subsec:semi_infinite_and_polar_sdr} and communication-first AO in \Cref{subsec:comm_first_rank_separated}. The \emph{Uniform} baseline uses the same sample count, uncertainty region, and communication-first AO, changing the sampling rule to uniform sampling. The \emph{Prediction center} baseline designs for the predicted object and UE centers alone to test the need for uncertainty-region coverage. The \emph{Beampattern} baseline matches a desired spatial response over the region \cite{Stoica2007MIMORadar}; its communication beam uses the predicted UE position, and the remaining power is assigned to sensing. The \emph{Prior-aware} baseline adapts \cite{Xu2024PriorInfo}, using the object-location prior to minimize an upper bound on the posterior Cram\'er--Rao bound under a communication-rate constraint. These last two baselines compare alternative sensing objectives and communication--sensing designs. The communication achievable rate is evaluated as \(\log_2(1+\mathrm{SINR}_{\rm true})\). All methods use the same independent \(257\)-point evaluation grid over the true object ellipse; the minimum sensing gain is the smallest response over this grid, averaged over trials.

\begin{figure}[!t]
\color{black}
\captionsetup{labelfont+={color=black},textfont+={color=black}}
    \centering
    \captionsetup[subfloat]{farskip=0pt}
    \includegraphics[width=0.90\columnwidth,trim=0 2.68in 0 0,clip]{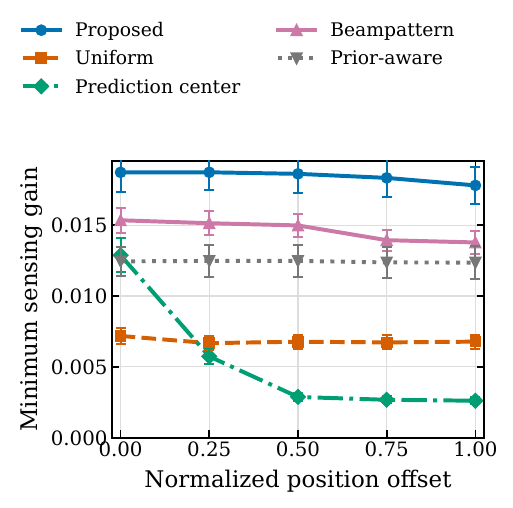}\par\nointerlineskip
    \subfloat[Minimum sensing gain]{
        \includegraphics[width=0.80\columnwidth,trim=0 0 0 1.00in,clip]{pics/P2_MEAN_MINIMUM_SENSING_GAIN.pdf}
        \label{fig:sampling_min_sensing_gain}
    }\par
    \subfloat[\rev{Communication achievable rate}]{
        \includegraphics[width=0.80\columnwidth,trim=0 0 0 0.72in,clip]{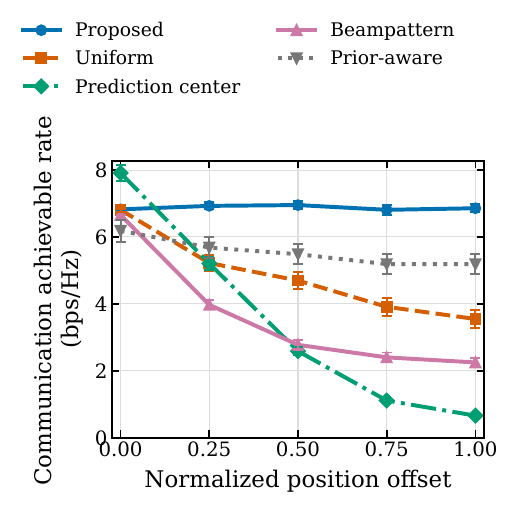}
        \label{fig:sampling_comm_rate}
    }
    \caption{Robust sampling and beamforming comparison versus normalized position offset.}
    \label{fig:sampling_optimization}
\end{figure}

\Cref{fig:sampling_min_sensing_gain} shows that the proposed method has the highest minimum sensing gain throughout the offset sweep. Its gain decreases by only \(4.9\%\), from \(0.0187\) to \(0.0178\). At the largest offset, this is \(29\%\) above \emph{Beampattern} and \(44\%\) above \emph{Prior-aware}, while \emph{Uniform} reaches \(0.00678\). The \emph{Prediction center} gain falls from \(0.0129\) to \(0.00261\), demonstrating the importance of uncertainty-region coverage as position errors increase. The comparison with \emph{Uniform} further supports selecting representative samples according to near-field steering correlation.

\Cref{fig:sampling_comm_rate} shows mean achievable rates of approximately \(6.8\)--\(7.0\)~bit/s/Hz for the proposed method. At the largest offset, its rate is \(6.86\)~bit/s/Hz, compared with \(5.19\) for \emph{Prior-aware}, \(3.55\) for \emph{Uniform}, \(2.25\) for \emph{Beampattern}, and \(0.66\) for \emph{Prediction center}. All four baseline mean rates are below the \(6.00\)~bit/s/Hz requirement corresponding to the \(18\)~dB SINR threshold. In particular, \emph{Beampattern} gives the second-highest sensing gain at this offset but a much lower communication rate. These results support uncertainty-region coverage together with communication-first power and covariance optimization to maintain both sensing response and communication performance under position errors.

\subsection{Closed-Loop Tracking Case Studies}
\label{subsec:sim_tracking_cases}

We evaluate whether the complete sensing, tracking, DT prediction, and beam-update loop can sustain communication and sensing under object motion and LoS blockage. \roundTwo{In the simulated point clouds, detection probability and position measurement noise depend on the sensing power computed from the DT channel.} The communication-rate threshold is \(R_{\min}=6~\mathrm{bit/s/Hz}\). The dynamic studies use \(N_{\rm RF}=10\), \(r_{\max}=9\), \(L_{\max}=80\), and \(Q_{\max}=12\); the adaptive group-count search starts at \(Q=3\).

\subsubsection{Dynamic Multi-Robot Tracking}
\label{subsec:sim_tracking_dynamic}

The dynamic-tracking case contains one communication robot and three sensing robots. We use ten independent seeds. The \rev{reference cell set} and \rev{active cell set} are constructed using predictions over $3.6$ and $1.8$~s, respectively. The group-count search starts at $Q=3$, and $Q$ is adjusted adaptively during the experiment. The mean group count is approximately three. The curves report mean performance, with pointwise 95\% confidence intervals across the ten seeds.

\emph{JSDM + prior-aware} combines covariance-based grouping \cite{Adhikary2013JSDM}, uniform sampling of the uncertainty regions, and prior-aware beamforming \cite{Xu2024PriorInfo}. \emph{Budget uniform} uses geometry-based grouping and uniformly scheduled updates to compare resource allocation under the same total sensing and update budgets. \emph{Prediction center} designs for the predicted UE and object centers alone, while \emph{Static DT} retains the initial DT-based beam design. \emph{UE-only} updates the communication beam using the tracked UE position and transmits no dedicated sensing beams. \emph{Sensing-only} updates the DT from sensing measurements without coupling it to a tracker and therefore cannot predict future object states; its sensing design imposes no communication constraints. The last two baselines test whether UE tracking alone or sensing-based DT updates without tracking can support dynamic DT maintenance.

Across the ten dynamic-tracking trials, full updates, beamforming reoptimization, and beam reuse account for 2.75\%, 78.83\%, and 18.42\% of the total number of update decisions made by the proposed method, respectively.

\begin{figure}[t]
\color{black}
\captionsetup{labelfont+={color=black},textfont+={color=black}}
    \centering
    \includegraphics[width=0.9\linewidth]{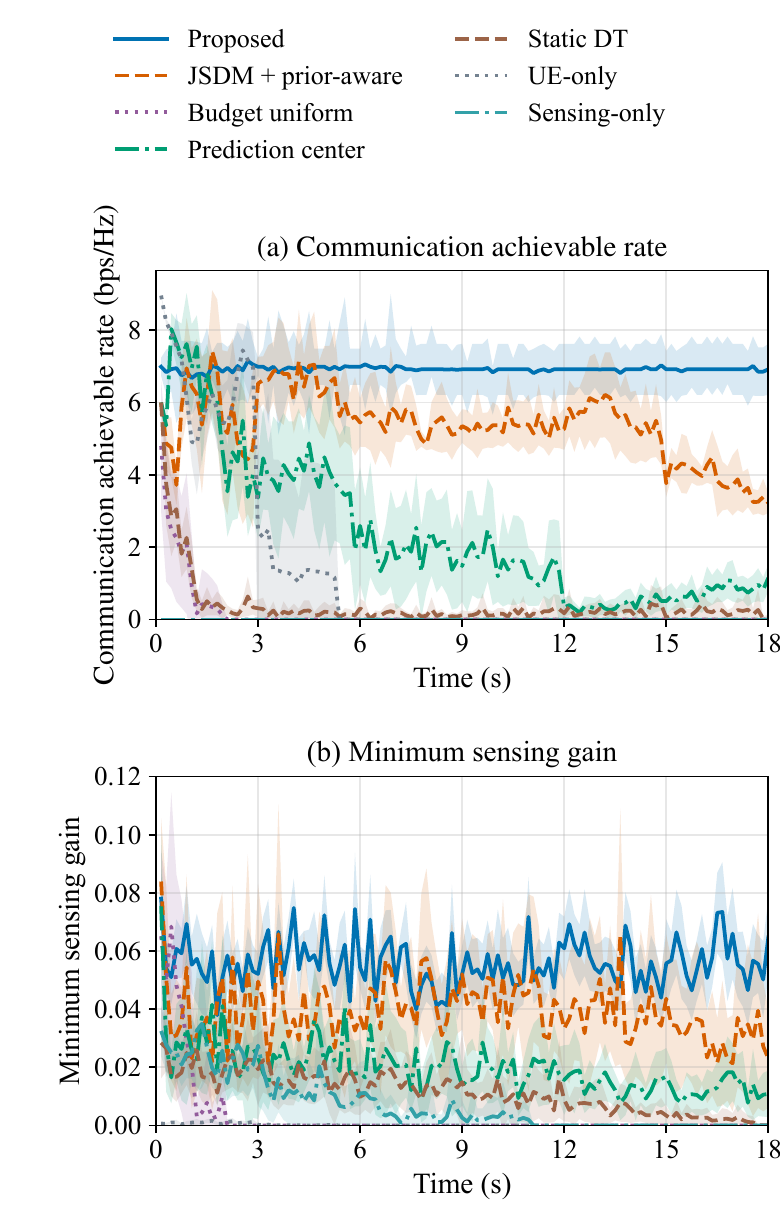}
    \caption{Dynamic multi-robot tracking performance. (a) \rev{Communication achievable rate}. (b) Minimum sensing gain. The panels share one legend, and the shaded regions show pointwise 95\% confidence intervals across ten independent seeds.}
    \label{fig:tracking_dynamic_rate_sensing}
\end{figure}

\Cref{fig:tracking_dynamic_rate_sensing}(a) shows that the proposed method maintains a mean communication rate above \(R_{\min}\) throughout the trace, with an overall mean of \(6.92~\mathrm{bit/s/Hz}\) and values between \(6.68\) and \(7.15~\mathrm{bit/s/Hz}\). Among the baselines, \emph{JSDM + prior-aware} has the highest average rate, \(5.37~\mathrm{bit/s/Hz}\); the proposed method improves on this value by \(29.0\%\). \emph{Prediction center} averages \(2.37~\mathrm{bit/s/Hz}\); \emph{Budget uniform}, \emph{Static DT}, \emph{UE-only}, and \emph{Sensing-only} have still lower average rates. Thus, none of these baselines meets the rate requirement on average in this dynamic scene.

\Cref{fig:tracking_dynamic_rate_sensing}(b) shows an average normalized minimum sensing gain of \(0.0558\) for the proposed method, compared with \(0.0392\) for \emph{JSDM + prior-aware}, a \(42.4\%\) improvement. The proposed mean gain ranges from \(0.0379\) to \(0.0780\), while the average gains of the other baselines do not exceed \(0.0197\). The proposed method achieves a higher average minimum sensing gain than \emph{Budget uniform} under the same total sensing and update budgets, supporting the joint use of sensing-cell grouping and prediction-based updates. The lower sensing gains of \emph{Prediction center} and \emph{Static DT} show the limitations of center-only coverage and fixed initial beams in this scene. Together, the communication and sensing results support dynamic DT maintenance using tracked UE and environmental-object states, state prediction, and coordinated beam updates.

\begin{table}[t]
\color{black}
\captionsetup{labelfont+={color=black},textfont+={color=black}}
    \centering
    \caption{\rev{Accuracy of object-center estimates} in dynamic multi-robot tracking, reported as mean [95\% CI] across ten independent seeds.}
    \label{tab:tracking_dynamic_performance}
    \footnotesize
    \setlength{\tabcolsep}{4pt}
    \renewcommand{\arraystretch}{1.08}
    \begin{tabular}{lll}
        \hline
        Method & Metric & Value \\
        \hline
        JSDM + prior-aware & Prediction error (m) & $0.1940~[0.1687,0.2194]$ \\
             & Posterior error (m) & $0.1862~[0.1628,0.2096]$ \\
        Proposed & Prediction error (m) & $0.1282~[0.1030,0.1535]$ \\
                 & Posterior error (m) & $0.1257~[0.1010,0.1505]$ \\
        \hline
    \end{tabular}
\end{table}

\Cref{tab:tracking_dynamic_performance} shows that the stronger sensing response is accompanied by more accurate object-center estimates. Relative to \emph{JSDM + prior-aware}, the proposed method reduces mean prediction error from \(0.1940\) to \(0.1282\)~m and posterior error from \(0.1862\) to \(0.1257\)~m, reductions of \(33.9\%\) and \(32.5\%\), respectively.

\subsubsection{LoS Channel Blockage}
\label{subsec:sim_tracking_blockage}

We finally test communication continuity when the direct LoS path is blocked in the smart-factory scene. The scene contains one communication robot, one moving blocker, and two reflecting objects. The BS configuration and transmit-power limit are unchanged, and the dynamically selected group count is typically about five. The shaded region in \Cref{fig:blockage_los_rate} marks the blockage interval. The \emph{Full rate} curve gives the communication-only upper bound under the same transmit-power limit, providing a reference for the communication performance when no sensing requirements are imposed.

\begin{figure}[t]
\color{black}
\captionsetup{labelfont+={color=black},textfont+={color=black}}
    \centering
    \includegraphics[width=\linewidth]{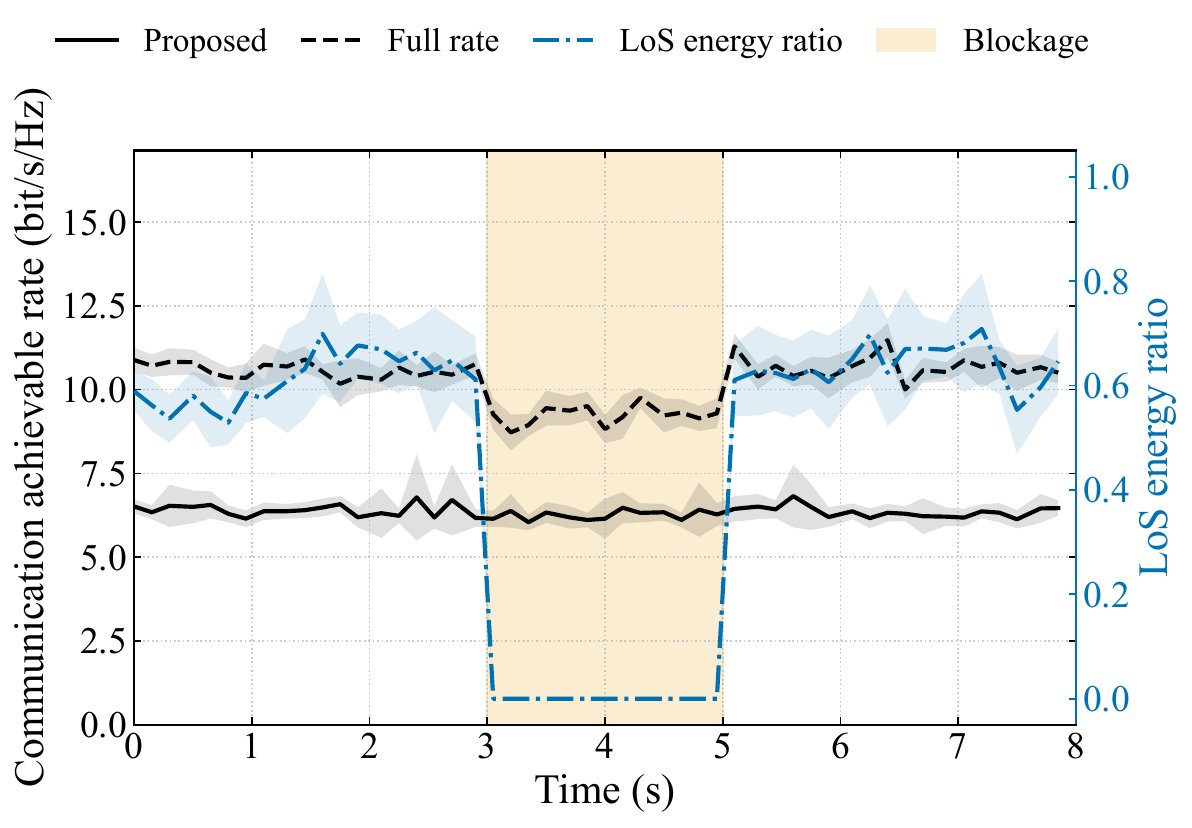}
    \caption{\rev{Communication achievable rate} and LoS energy ratio under dynamic blockage. \rev{\emph{Full rate} is the communication-only upper bound. Curves show mean values with uncertainty bands. The shaded vertical region marks} the \rev{blockage interval}.}
    \label{fig:blockage_los_rate}
\end{figure}

The LoS energy ratio is the direct-path energy divided by the sum of LoS and non-line-of-sight (NLoS) component energies. During the \(3\)--\(5\)~s blockage interval shown in \Cref{fig:blockage_los_rate}, this ratio drops to zero, and the \emph{Full rate} curve decreases because the LoS path is unavailable. The proposed method maintains a mean communication rate above \(R_{\min}=6~\mathrm{bit/s/Hz}\) throughout the trace, with an average of \(6.25~\mathrm{bit/s/Hz}\) during blockage and a minimum mean rate of \(6.04~\mathrm{bit/s/Hz}\). These results demonstrate that the proposed method can sustain communication during temporary LoS blockage through reflected NLoS paths while supporting sensing.

\end{revision}
\begin{revision}
\section{Discussion}
\label{sec:discussion}

This section discusses measurement overhead, sensing accuracy, computation time, synchronization, and the quality of information about the scene and its materials in practical implementations of the proposed framework. In a moving scene, the UE and objects continue to move while sensing measurements are collected and new beams are computed. State prediction and beam activation therefore need to account for the sensing-cycle duration $Q_kT_{\rm p}$, computation time, and beam-switching time. The reported CPU computation times exceed the sensing-cycle duration. Reusing sensing-channel samples, groups, and transmit subspaces reduces computation. DT channel generation can use GPU acceleration \cite{AitAoudia2025SionnaRTTechReport}. Channel generation at different positions and beamforming for different sensing groups can also run in parallel to reduce computation time.

Measurement noise and missed detections affect tracking accuracy and should be reflected in the uncertainty regions used for DT sampling. The sensing transmitter and receiver need to be synchronized so that measurements from different sensing slots can be processed and combined consistently. Sensing measurements update the tracked UE and object states for subsequent DT channel prediction. Measured communication channels can help refine the static scene and material information used in these predictions. Testing the tracking and beamforming loop in a physical environment using measured communication channels and sensing data is left for future work.
\end{revision}

\section{Conclusion}
\label{sec:conclusion}
This paper studied dynamic DT maintenance for communication-centric near-field ISAC.
\rev{The proposed method samples tracking-based UE and object uncertainty regions in the polar domain using column coherence and generates DT channel samples for robust beamforming. It uses sensing-cell grouping under normalized probing-power and sensing-rank limits, together with prediction-based beam updates, to coordinate communication-first transmit beamforming and sequential sensing. Numerical results show lower group effective ranks, shorter beam-design time, higher minimum sensing gain, and more accurate tracking. The method also sustains communication performance under motion and LoS blockage.}
Future work may extend the method to multi-user near-field ISAC with user scheduling and inter-user interference management.
\appendices

\section{\rev{Polar-Domain Sampling and Lookup of Steering-Vector Inner Products}}
\label[appsec]{app:polar_sampling}

This appendix summarizes the Fresnel approximation underlying the polar sampling grid in \Cref{eq:polar_grid_spacing} \cite{Cui2022XLNearField}.
The element distance is approximated as \(r^{(n)}\approx r-x_n\theta+x_n^2(1-\theta^2)/(2r)\).
{\color{black}
For a fixed direction cosine \(\theta_k\), the nonuniform distance samples are \(r_{s,k}=Z_\Delta(1-\theta_k^2)/s\), \(s=1,2,\ldots\).
The column with \(s=0\) has \(\nu_s=0\) and contains only the linear angular phase.
This column is used for grouping; DT channel queries still use the finite representative positions in \Cref{eq:polar_cell_dt_channels}.

For two polar-domain samples \(a=(k_a,s_a)\) and \(b=(k_b,s_b)\),
write \(\Delta k=k_b-k_a\) and \(\Delta s=s_b-s_a\).
The phase in the product
\([\widetilde{\mathbf a}(k_a,s_a)]_n^*[\widetilde{\mathbf a}(k_b,s_b)]_n\)
is \(\frac{2\pi x_n}{\lambda_c}\Delta k\Delta_\theta
-\frac{\pi x_n^2}{\lambda_c}\Delta s\Delta_\nu\).
Substituting \(x_n=N_td_{\rm ant}\xi_n\),
\(d_{\rm ant}=\lambda_c/2\), and the grid spacings in
\Cref{eq:polar_grid_spacing} gives
\(2\pi\Delta k\xi_n-2\pi\beta_\Delta^2\Delta s\xi_n^2\).
Averaging the complex exponentials over the array elements yields the
finite sum in \Cref{eq:complex_inner_product_table}, which depends only
on \((\Delta k,\Delta s)\).
The lookup table retains these normalized complex inner products, with
entries satisfying
\begin{equation}
    \widetilde{\mathbf a}(k_a,s_a)^H
    \widetilde{\mathbf a}(k_b,s_b)
    =c_{N_t}(k_b-k_a,s_b-s_a).
    \label{eq:app_complex_lookup_rule}
\end{equation}
Consequently, the matrix assembled from these entries is exactly
$\widetilde{\mathbf A}_G^H\widetilde{\mathbf A}_G$ and is Hermitian
positive semidefinite. The pairwise column coherence is
$|c_{N_t}(k_b-k_a,s_b-s_a)|$.
}

\begin{revision}
\section{Sampling of Uncertainty Regions and Sensing Rank}
\label[appsec]{app:regional_spectral_concentration}

This appendix establishes bounds on spectral concentration and
low-dimensional approximation error for the weighted matrix $\mathbf S_G$
constructed from the sampled uncertainty regions. These bounds give
sufficient conditions for satisfying the sensing-rank limit used in grouping.

For a candidate group $G$, let $G_i$ be the subset of cells associated with object
$i$, and let $\mathcal I_G$ index the nonempty subsets, with
$I_G=|\mathcal I_G|$. For each $i\in\mathcal I_G$, choose a reference
point $(\theta_i^0,\nu_i^0)$ in the polar domain and define
\begin{equation}
\begin{aligned}
w_{\theta,i}&=\max_{\ell\in G_i}|\theta_{k_\ell}-\theta_i^0|,\\
w_{\nu,i}&=\max_{\ell\in G_i}|\nu_{s_\ell}-\nu_i^0|.
\end{aligned}
\label{eq:app_group_polar_spans}
\end{equation}
When obtaining these spans from the uncertainty regions, the grid mapping
in \Cref{eq:polar_angle_distance_samples} contributes offsets of at most
$\Delta_\theta/2$ in $\theta$ and less than $\Delta_\nu$ in $\nu$.
With $x_{\max}=\max_n|x_n|$, the phase variation from this reference point is bounded by
\begin{equation}
h_i=\frac{2\pi x_{\max}}{\lambda_c}w_{\theta,i}
    +\frac{\pi x_{\max}^2}{\lambda_c}w_{\nu,i}.
\label{eq:app_regional_phase_bound}
\end{equation}

\begin{proposition}
\label{prop:regional_dominant_subspace}
For an integer $p\geq1$, let
\begin{equation}
\begin{aligned}
r_0&=\min\{N_t,M_G,I_G(2p-1)\},\\
\eta_G(p)&=
\frac{\displaystyle\sum_{i\in\mathcal I_G}
\sum_{\ell\in G_i}\varrho_\ell(h_i^p/p!)^2}
{\operatorname{tr}(\mathbf S_G)}.
\end{aligned}
\label{eq:app_regional_dimension_error}
\end{equation}
The leading $r_0$ eigenvectors retain a spectral-energy fraction satisfying
\begin{equation}
\frac{\sum_{m=1}^{r_0}\lambda_m}{\operatorname{tr}(\mathbf S_G)}
\geq1-\eta_G(p).
\label{eq:app_regional_spectral_concentration}
\end{equation}
Moreover, the conditions
\begin{equation}
r_0\leq r_{\max},\qquad
\eta_G(p)<\frac{\epsilon_{\rm eig}}{r_0+\epsilon_{\rm eig}}
\label{eq:app_geometric_rank_certificate}
\end{equation}
ensure $r_G\leq r_0\leq r_{\max}$ under \Cref{eq:retained_dimension}.
\end{proposition}

\begin{IEEEproof}
After factoring out the steering phase at the reference point in
\Cref{eq:sampled_near_field_steering},
the remaining real phase for $\ell\in G_i$ is
\begin{equation}
z_{n,\ell}=\frac{2\pi x_n}{\lambda_c}(\theta_{k_\ell}-\theta_i^0)
-\frac{\pi x_n^2}{\lambda_c}(\nu_{s_\ell}-\nu_i^0),
\label{eq:app_local_steering_phase}
\end{equation}
with $|z_{n,\ell}|\leq h_i$. The degree-$(p-1)$ Taylor approximation to
$e^{\mathrm j z_{n,\ell}}$ has error at most $h_i^p/p!$ and is a polynomial
in $x_n$ of degree at most $2p-2$. Thus, the approximating columns for each
object span a subspace of dimension at most $2p-1$. The resulting matrix
$\widetilde{\mathbf A}_{G,p}$ has rank at most $r_0$ and satisfies
\begin{equation}
\left\|(\widetilde{\mathbf A}_G-\widetilde{\mathbf A}_{G,p})
\mathbf D_G^{1/2}\right\|_F^2
\leq\eta_G(p)\operatorname{tr}(\mathbf S_G).
\label{eq:app_weighted_steering_approximation}
\end{equation}
The leading $r_0$ eigenvectors minimize the weighted projection error,
whose minimum is $\sum_{m>r_0}\lambda_m$. This proves
\Cref{eq:app_regional_spectral_concentration}. The conditions in
\Cref{eq:app_geometric_rank_certificate} give
$\lambda_1\geq(1-\eta_G(p))\operatorname{tr}(\mathbf S_G)/r_0$ and
$\lambda_{r_0+1}\leq\eta_G(p)\operatorname{tr}(\mathbf S_G)$, with
$\lambda_{N_t+1}=0$. Hence
$\lambda_{r_0+1}/\lambda_1\leq r_0\eta_G(p)/(1-\eta_G(p))<\epsilon_{\rm eig}$,
so $r_G\leq r_0$.
\end{IEEEproof}

\section{Cell Projection Loss and Probing Power}
\label[appsec]{app:group_projection_power}

For the selected $\mathbf U_G$, define the retained cell energy and worst
projection loss as
\begin{align}
q_{G,\ell}
&=\left\|\mathbf U_G^H\widetilde{\mathbf a}_\ell\right\|_2^2
=\frac{1}{\varrho_\ell}\sum_{m=1}^{r_G}\lambda_m|v_{\ell m}|^2,
\label{eq:cell_projection}\\
\delta_G&=\max_{\ell\in G}(1-q_{G,\ell}).
\label{eq:app_worst_cell_projection_loss}
\end{align}
Let $\varrho_{G,\min}=\min_\ell\varrho_\ell>0$,
$\varrho_{G,\max}=\max_\ell\varrho_\ell$, and
$\mathbf P_G=\mathbf U_G\mathbf U_G^H$. The residual matrix
$\sum_\ell\varrho_\ell(\mathbf I-\mathbf P_G)
\widetilde{\mathbf a}_\ell\widetilde{\mathbf a}_\ell^H
(\mathbf I-\mathbf P_G)$ has largest eigenvalue $\lambda_{r_G+1}$.
Each positive-semidefinite summand gives
$\varrho_\ell(1-q_{G,\ell})\leq\lambda_{r_G+1}$, so
\begin{equation}
\delta_G\leq\min\!\left\{1,
\frac{\lambda_{r_G+1}}{\varrho_{G,\min}}\right\}
\leq\min\!\left\{1,
\frac{\epsilon_{\rm eig}\lambda_1}{\varrho_{G,\min}}\right\}.
\label{eq:app_selected_cell_projection_loss}
\end{equation}
For a prescribed $\delta_0\in(0,1)$, the condition
$\epsilon_{\rm eig}\lambda_1\leq\delta_0\varrho_{G,\min}$
therefore guarantees $\delta_G\leq\delta_0$.

\begin{proposition}
\label{prop:probing_power_bounds}
\label{prop:projection_loss_power}
For a candidate group satisfying $r_G\leq r_{\max}$, the probing-power
problem has a finite optimal value if and only if $\delta_G<1$. In this case,
\begin{equation}
\max_{\ell\in G}\frac{1}{\varrho_\ell q_{G,\ell}}
\leq L_G\leq\frac{r_G}{\min_{\ell\in G}\varrho_\ell q_{G,\ell}},
\label{eq:group_load_leakage_bound}
\end{equation}
and consequently
\begin{equation}
\frac{1}{\varrho_{G,\max}(1-\delta_G)}
\leq L_G\leq\frac{r_G}{\varrho_{G,\min}(1-\delta_G)}.
\label{eq:app_projection_loss_power_bounds}
\end{equation}
For any required sensing power $\tau>0$ per cell, an optimal allocation gives
\(\mathbf W_G(\tau)=\tau\mathbf U_G\operatorname{diag}(\mathbf x_G^\star)\mathbf U_G^H\)
with
\begin{equation}
\begin{aligned}
\varrho_\ell\widetilde{\mathbf a}_\ell^H
\mathbf W_G(\tau)\widetilde{\mathbf a}_\ell&\geq\tau,
\quad\ell\in G,\\
\operatorname{rank}(\mathbf W_G(\tau))&\leq r_G,\qquad
\operatorname{tr}(\mathbf W_G(\tau))=\tau L_G.
\end{aligned}
\label{eq:app_group_rank_power_guarantee}
\end{equation}
\end{proposition}

\begin{IEEEproof}
If $\delta_G=1$, a cell has zero projection and its LP constraint is
infeasible. Otherwise, $c_G=\min_\ell\varrho_\ell q_{G,\ell}>0$, and the
equal allocation $x_{G,m}=1/c_G$ is feasible with total power $r_G/c_G$.
For any feasible allocation of total power $L$,
$1\leq\sum_m x_{G,m}\lambda_m|v_{\ell m}|^2\leq L\varrho_\ell q_{G,\ell}$.
This proves \Cref{eq:group_load_leakage_bound}. Using
$q_{G,\ell}\geq1-\delta_G$ and the cell attaining the largest loss gives
\Cref{eq:app_projection_loss_power_bounds}.
Finally, \Cref{eq:cell_eigenvector_gain_identity} and the LP constraints
give the responses in \Cref{eq:app_group_rank_power_guarantee};
orthonormality of $\mathbf U_G$ gives the stated rank bound and trace of $\mathbf W_G(\tau)$.
\end{IEEEproof}

A feasible group satisfying $r_G\leq r_{\max}$ and $L_G\leq L_{\max}$
therefore admits this covariance
with rank at most $r_{\max}$ and power at most $\tau L_{\max}$. The lower
bound in \Cref{eq:group_load_leakage_bound} also implies
\begin{align}
q_{G,\ell}&\geq\frac{1}{\varrho_\ell L_{\max}},\quad\ell\in G,
\label{eq:lmax_projection_consequence}\\
\delta_G&\leq1-\frac{1}{\varrho_{G,\max}L_{\max}}<1.
\label{eq:lmax_leakage_consequence}
\end{align}
Together with \Cref{eq:app_geometric_rank_certificate}, the condition
\begin{equation}
\varrho_{G,\min}\geq\epsilon_{\rm eig}\operatorname{tr}(\mathbf S_G)
+\frac{r_0}{L_{\max}}
\label{eq:app_joint_group_certificate}
\end{equation}
guarantees both grouping limits: since
$\lambda_1\leq\operatorname{tr}(\mathbf S_G)$,
\Cref{eq:app_selected_cell_projection_loss,eq:app_projection_loss_power_bounds}
give $\delta_G<1$ and
$L_G\leq r_0/[\varrho_{G,\min}-\epsilon_{\rm eig}
\operatorname{tr}(\mathbf S_G)]\leq L_{\max}$.
\end{revision}

\printbibliography

\vfill

\end{document}